%% file: main.tex
\RequirePackage{fix-cm}
\documentclass[manuscript]{acmart}
\acmJournal{TOSEM}
\setcopyright{none}
\acmDOI{}
\acmVolume{---}
\acmNumber{---}

\ifPDFTeX
  \usepackage[T1]{fontenc}
  \usepackage[utf8]{inputenc}
\fi
\usepackage{graphicx}
\usepackage{booktabs}
\usepackage{tabularx}
\usepackage{makecell}
\usepackage{amsmath}
\usepackage{pifont}
\usepackage{xcolor}
\usepackage{microtype}
\usepackage{url}
\usepackage{natbib}
\usepackage{hyperref}
\usepackage{cleveref}
\usepackage{tcolorbox}
\tcbuselibrary{skins,breakable}

\DeclareRobustCommand{\surveyedit}[1]{#1}
\crefname{figure}{Figure}{Figures}
\Crefname{figure}{Figure}{Figures}

\newcommand{\cmark}{\ding{51}}%
\newcommand{\xmark}{\ding{55}}%

\usepackage{listings}
\lstdefinestyle{dspy}{
    language=Python,
    basicstyle=\ttfamily\small,
    keywordstyle=\color{blue},
    stringstyle=\color{teal},
    commentstyle=\color{gray},
    numberstyle=\tiny,
    stepnumber=1,
    numbersep=5pt,
    frame=single,
    rulecolor=\color{black},
    breaklines=true,
    showstringspaces=false,
    tabsize=2
}

\begin{document}

\title[Code Review Comment Smells]{Code Review Comment Smells: Bridging Context-Aware LLM Classification and Practitioner Perspectives}

\author{Şükrü Eren Gökırmak}
\orcid{0009-0003-2128-7872}
\affiliation{%
  \department{Department of Computer Engineering}
  \institution{Bilkent University}
  \city{Ankara}
  \country{Turkey}}
\email{erengokirmak@bilkent.edu.tr}

\author{Semih Çağlar}
\orcid{0009-0003-1311-5747}
\affiliation{%
  \department{Department of Computer Engineering}
  \institution{Bilkent University}
  \city{Ankara}
  \country{Turkey}}
\email{semih.caglar@ug.bilkent.edu.tr}

\author{Eray Tüzün}
\orcid{0000-0002-5550-7816}
\affiliation{%
  \department{Department of Computer Engineering}
  \institution{Bilkent University}
  \city{Ankara}
  \country{Turkey}}
\email{eraytuzun@cs.bilkent.edu.tr}
\renewcommand{\shortauthors}{Gökırmak et al.}

\begin{abstract}

\textit{Context:}
Code review comment smells are recurring patterns of low-quality feedback. Detecting them may require the surrounding discussion.

\textit{Objective:}
We investigate how review context, exemplar selection, and retrieval-augmented generation (RAG) affect smell detection and how practitioners perceive our taxonomy.

\textit{Method:}
We evaluated three large language models on 448 manually labeled OpenStack Nova comments, reporting median macro-F1 across five runs per configuration. We surveyed 43 practitioners about our taxonomy of six smells and three useful intents.

\textit{Results:}
Adding replies to the diff-only baseline raised macro-F1 for GPT-5-mini (0.4244 to 0.4521) and LLaMA-3.3 (0.3908 to 0.4221), but not for DeepSeek-V4-Pro. Including other pull request threads unconditionally reduced performance. Limiting them to 15 comments with referential keywords outperformed replies alone in seven of twelve comparisons. Neither manual nor BM25-based exemplar selection reliably outperformed zero-shot prompting. RAG did not improve macro-F1 in our configuration. In our survey, 86.0\% endorsed the taxonomy for human comments and 72.1\% for automated comments. Asked to select one or both proposed tools, 83.7\% chose real-time feedback on draft comments.

\textit{Conclusions:}
Review tools should prioritize detecting \textit{Incorrect} and \textit{Vague} comments. These were the most common smells that a majority rated negatively, yet our best classifier typically labeled them as useful.

\end{abstract}


\maketitle
\begingroup
\makeatletter
\ifdefined\@footnotetext@nolink
  \let\@footnotetext\@footnotetext@nolink
\fi
\makeatother
\renewcommand{\thefootnote}{}
\footnotetext{This article extends our EASE 2026 paper~\citep{semihalar_2026_automated}.}
\endgroup

\section{Introduction}\label{sec:intro}

Modern code review (MCR) is a collaborative practice in which developers asynchronously examine peers' code changes to identify defects, suggest improvements, and share knowledge \citep{modern_code_review_bacchelli_intro, umutcihanpaper}. Emerging as a lightweight alternative to formal Fagan inspections \citep{fagan_inspection}, modern code review has become a standard practice across both industrial and open-source software development \citep{rigby_bird_convergent_software_peer_review_intro, google_code_review_case_study}. While beneficial, MCR imposes substantial time costs: developers spend approximately 10--15\% of their working time on reviews, often leading to backlogs and delayed integration \citep{bosu2017_process_aspects_code_review, code_reviews_slows_us}.

One of the primary artifacts of MCR is code review comments (CRC) \citep{bosu2015useful}. In the pull-based development model, pull request (PR) authors primarily receive feedback through code review comments and typically refer to these comments while preparing further patch submissions \citep{bosu2015useful, chen_clear_crc}. Because authors act on these comments, their quality affects both how efficiently review time is spent and whether it leads to better code. Automated feedback could help reviewers identify and revise vague or incorrect comments before posting them.

Most prior studies focusing on CRC usefulness fall along two lines of research: quality-oriented evaluation and topic-oriented classification. In the case of quality-oriented evaluation, earlier work such as \citet{bosu2015useful} frames the problem as a binary classification of \emph{useful} versus \emph{non-useful} comments, followed by approaches like \emph{RevHelper}~\citep{predicting_usefulness_of_code_review_comments_rahman} and subsequent studies that distinguish \emph{actionable} from \emph{non-actionable} comments~\citep{rahman2024}. More recent frameworks, including \emph{EvaCRC}~\citep{EvaCRC} and \emph{ClearCRC}~\citep{chen_clear_crc}, extend this perspective by evaluating comments along multiple quality dimensions; however, they stop short of identifying fine-grained smell types or explaining the underlying causes of low-quality feedback.
In the case of topic-oriented classification, prior work aims to characterize the content or functional purpose of review comments rather than their quality. \citet{zhixing} define four high-level categories with 11 subcategories, while \citet{journal_classification} introduce CommentBERT, covering 12 content themes such as logic, API usage, and documentation. These approaches typically assume that comments are substantive and useful, and while some categories overlap with low-quality aspects, they are generally coarse-grained and do not distinguish concrete reasons why a CRC is low-quality.

Neither line of work identifies the specific reasons why a comment is low-quality. To address this gap, we use a taxonomy that distinguishes recurring patterns of low-quality feedback (\emph{CRC smells}) from useful review comments~\citep{semihalar_2026_automated}. Our dataset consists of 448 manually labeled comments from OpenStack Nova. The taxonomy includes nine categories: \textit{Incorrect}, \textit{Vague}, \textit{Redundant}, \textit{Unrelated}, \textit{Toxic}, \textit{Praise}, \textit{Actionable}, \textit{Question}, and \textit{Clarification}. The first six are CRC smells. We count \textit{Praise} among them because it gives the author little to act on in the current change. The last three represent healthy review discourse and let the classifier recognize comments that are not smells. To classify these comments, we use large language models (LLMs), which have proven effective in programming and natural language tasks~\citep{survey_evaluation_large_language_models_chang, zan-etal-2023-large-language-models}.

We examine how much context an LLM needs to classify a review comment. A comment and its diff hunk may not be enough. For example, a reviewer who writes ``ditto'' may be repeating a request made in another thread. We therefore collect the reply thread and the other threads from the same pull request for every comment, and test whether including them improves classification. Classification may also depend on which labeled examples the model sees and on project knowledge that the diff does not contain, such as the project's contributor guidelines or the specification of the feature being changed. We therefore also examine exemplar selection and retrieval-augmented generation (RAG) using project documentation. Finally, we survey software practitioners about how well the taxonomy fits comments from human and automated reviewers.
We pose the following research questions:

\begin{itemize}
    \item \textbf{RQ1.} What is the trade-off between expanding contextual scope (from the local diff hunk to the reply thread and other comment threads in the pull request) and detection performance (macro-F1) in identifying inline CRC smells?

    \item \textbf{RQ2.} How is the detection of inline CRC smells using LLMs affected by different methods of exemplar selection in terms of macro-F1 score?

    \item \textbf{RQ3.} Does incorporating the project's developer documentation and specifications through Retrieval-Augmented Generation (RAG) improve the macro-F1 performance of CRC smell classification compared to a no-RAG baseline?

    \item \textbf{RQ4.} What is the perception of software practitioners about the taxonomy of CRC smells?
\end{itemize}

Building on the taxonomy and dataset of 448 labeled comments introduced in~\citep{semihalar_2026_automated}, we make two new contributions.
\begin{itemize}
    \item An empirical evaluation of how review context, exemplar selection, and retrieval-augmented generation affect CRC smell classification across three LLMs.
    \item A survey of 43 practitioners examining how well the taxonomy applies to comments from human and automated reviewers.
\end{itemize}

The remainder of this paper is organized as follows: Section \ref{sec:related} provides information on related prior work. Section \ref{sec:methodology} details the methodology used to answer the posed research questions. Section \ref{sec:results} reports our results. Section \ref{sec:discussion} presents interpretations of results. Section \ref{sec:threats} outlines threats to validity. Section \ref{sec:conclusion} concludes the paper and suggests potential extensions of this work.

\section{Related Work}\label{sec:related} We organize this section into three parts covering comment taxonomies (Section~\ref{sec:related_taxonomies}), quality-focused datasets \mbox{(Section~\ref{sec:noise_datasets})}, and classification methods \mbox{(Section~\ref{sec:related_classification})}.

\input{related_work.tex}

\section{Methodology}\label{sec:methodology}

\begin{figure*}[!htbp]
  \centering
  \includegraphics[width=0.8\textwidth]{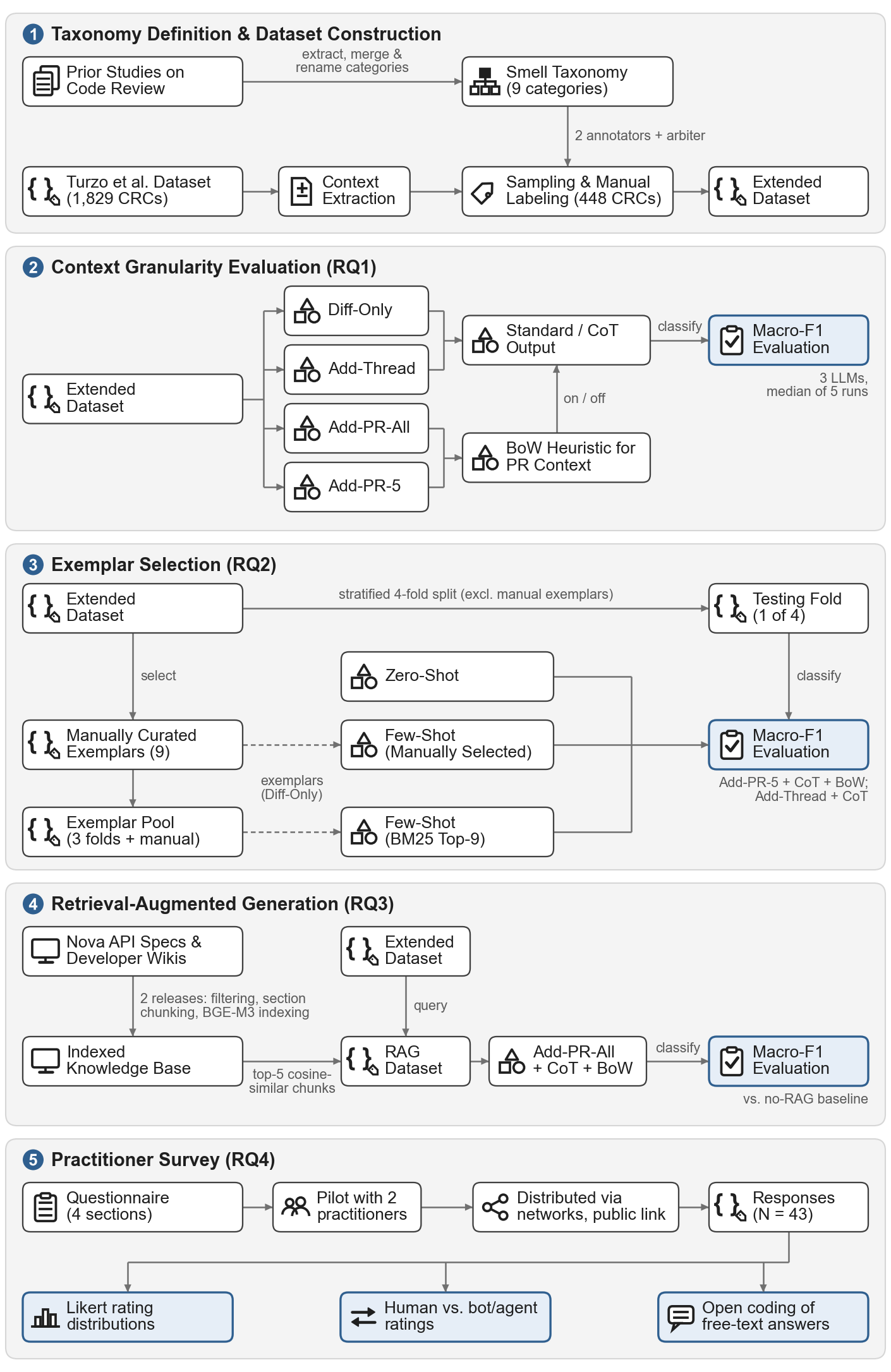}
  \caption{Methodology overview.}\label{fig:method}
\end{figure*}

This section covers the overall workflow and experimental setup. An overview of our methodology is shown in Figure~\ref{fig:method}. Section~\ref{sec:taxonomy_definition} covers taxonomy definition, Section~\ref{sec:methodology_dataset} covers dataset construction and augmentation, Section~\ref{sec:manual_labelling} covers manual labeling, Section~\ref{sec:methodology_rq1} covers the comparison of differing context levels provided to the LLMs, Section~\ref{sec:methodology_rq2} covers exemplar selection techniques, Section \ref{sec:methodology_rq3} details the RAG pipeline construction, and Section~\ref{sec:methodology_survey} describes the design of the practitioner survey.

\subsection{Taxonomy Definition}\label{sec:taxonomy_definition}

\begin{table*}[t]
\centering
\caption{Taxonomy of review comments with examples, justifications for each category, and the counts of each category.}
\label{tab:comment_taxonomy}
\small
\begin{tabularx}{\linewidth}{@{}lXXcc@{}}
\toprule
\textbf{Category} & \textbf{Brief Definition} & \textbf{Example Comment} & \textbf{Supporting Studies} & \textbf{Count} \\
\midrule
\textbf{Incorrect} & Claims a specific problem in the code, but that claim is false for the current patch. &
there should be 'True'? (refer to Figure~\ref{fig:incorrect_example}) & \cite{what_makes_a_code_review_useful, turzo_dataset} & 19 \\
\addlinespace[0.4em] \hline \addlinespace[0.4em]

\textbf{Toxic} & Uses hostile, rude, or mocking language instead of a professional tone. &
ugh. this kind of embedded tribal knowledge is just terrible and is an example of why the PCI module is so hard to work with :( & \cite{what_makes_a_code_review_useful, the_stfu_phenomenon, curated_code_reviews, chen_clear_crc, toxic_review} & 10 \\
\addlinespace[0.4em] \hline \addlinespace[0.4em]

\textbf{Unrelated} & Unrelated to the current diff or PR scope. &
Tolkien would be proud & \cite{predicting_usefulness_of_code_review_comments_rahman, curated_code_reviews, chen_clear_crc} & 8 \\
\addlinespace[0.4em] \hline \addlinespace[0.4em]

\textbf{Vague} & Hints at an issue but does not clearly state what/where/why, so it is hard to act on. &
Whoops & \cite{what_makes_a_code_review_useful, curated_code_reviews, chen_clear_crc} & 13 \\
\addlinespace[0.4em] \hline \addlinespace[0.4em]

\textbf{Redundant} & Restates information already obvious from the code, adding no new insight or request. &
weird that this even existed in the first place & \cite{information_needs_in_cr} & 39 \\
\addlinespace[0.4em] \hline \addlinespace[0.4em]

\textbf{Praise} & Primarily praises the code change without suggesting any changes. &
thank you for making this into something somewhat understandable with some code comments. & \cite{bosu2015useful, what_makes_a_code_review_useful} & 70 \\
\addlinespace[0.4em] \hline \addlinespace[0.4em]

\textbf{Useful} & High-value feedback that improves the PR. & & & 289 \\
\hspace{1em} Question & Primarily asks for clarification about this change, without directly requesting a code change. &
Why do you need this mock? & \cite{modern_code_review_bacchelli_intro, what_makes_a_code_review_useful, EvaCRC} & 50 \\
\hspace{1em} Actionable & Explains a concern and recommends a code change. &
you can use decorator instead of this. & \cite{bosu2015useful, curated_code_reviews} & 176 \\
\hspace{1em} Clarification & Adds helpful context/explanation about the code change; does not request a code change. &
I guess this works to fail scheduling because we don't use the PlacementFixture. & \cite{modern_code_review_bacchelli_intro, information_needs_in_cr} & 63 \\
\bottomrule
\end{tabularx}
\end{table*}

\begin{figure}[t]
  \centering
  \includegraphics[width=0.7\linewidth]{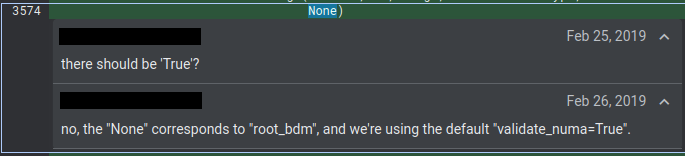}
  \caption{An example of an \emph{Incorrect} review comment, where the reviewer claims a mistake despite the code being correct under the intended logic.}\label{fig:incorrect_example}
\end{figure}

We define a taxonomy for human review comments that is designed to be
(i) smell-focused,
(ii) single-label, with categories defined to be mutually exclusive,
(iii) operational for annotators, and
(iv) actionable for automated tooling.
Our smell-focused taxonomy additionally includes non-smell categories for useful intents (\emph{Actionable}, \emph{Question}, and \emph{Clarification}), reflecting the mixed nature of real review threads.

We derived the categories from prior empirical studies on code review practices. We reviewed prior work on
(i) usefulness of code review comments,
(ii) code review comment classification, and
(iii) reviewer intent and communication patterns,
and extracted candidate categories.
Following prior research on what makes code review comments useful (e.g., specificity, relevance to the diff, and a constructive tone), we include both \emph{constructive intents} (e.g., actionable suggestions, questions, clarifications) and \emph{low-value} categories that violate these principles (e.g., vague, incorrect, redundant, unrelated, or toxic feedback). We merged semantically overlapping categories and renamed categories for consistency. We include \textit{Praise} as a smell label. Although praise can support a positive review climate and reinforce desired practices \citep{bosu2015useful}, prior work also finds that praise provides limited actionable value for the current change and is often rated as less useful than other comment types \citep{bosu2015useful,what_makes_a_code_review_useful}. Table~\ref{tab:comment_taxonomy} shows the resulting taxonomy.

\subsection{Dataset Construction}\label{sec:methodology_dataset}
We constructed our dataset by reusing a prior dataset provided by~\citet{turzo_dataset}. We selected this corpus because it provides per-comment links to the original Gerrit patch set/review thread, allowing direct inspection of the full discussion when additional context was needed, and because its established review-centric taxonomy offers a practical basis that we can re-map into our smell-focused labels.
The dataset (\(N=1{,}829\)) is composed of code review comments done on the OpenStack Nova project, written in Python, and includes five high-level categories: \emph{Functional}, \emph{Refactoring}, \emph{Documentation}, \emph{Discussion}, and \emph{False Positive}.
Nova uses Gerrit, where a \emph{change} and its successive \emph{patch sets} play the role of a pull request and its revisions. For consistency with the wider literature, we use the pull request terminology throughout.

\paragraph{Removing comments without a diff hunk.}
We use the patch set URL from the original dataset to fetch the corresponding diff, then extract the specific diff hunk tied to each review comment. We drop comments that are not linked to any changed lines (i.e., lacking an associated diff hunk), since each comment is classified together with the code it refers to.

\paragraph{Selecting smell candidates.}
For our study, we explicitly target low-quality code review comments. To this end, we extract from the remaining comments all comments labeled as \emph{False Positive} or the \textit{Discussion} subcategory \emph{Praise}, as these categories are likely to fit the smell categories in our taxonomy. This selection results in a subset of 224 comments.

\paragraph{Adding useful comments.}
To ensure a more balanced distribution between smell and non-smell comments, we randomly sample an additional 224 comments from the remaining categories in the dataset.
This random sampling results in an equal number of comments for the non-smell set ($N=224$), bringing the total size of our dataset to 448 code review comments.

\paragraph{Context extraction.}
For each of the 448 comments, we record the span of code referenced by the comment and mark it with delimiters in its hunk.
We also pull the \texttt{change\_id}, \texttt{revision\_id}, \texttt{file\_name}, and \texttt{comment\_id} fields for each comment from the original dataset, since these are needed to query the OpenDev Gerrit API and to build the RAG pipeline. Using these fields, we query the Gerrit API for each comment to obtain: (1) the reply thread attached to the original comment, (2) every other comment thread on the same revision, including their diff hunks with delimiters marking the commented code, (3) the commit message for the revision the comment belongs to, and (4) the comment's timestamp.

\subsection{Manual Labeling}\label{sec:manual_labelling}
We applied a two-stage protocol to assign exactly one category from our taxonomy to each review comment. For each item, annotators were shown (i) the comment text, (ii) the associated unified diff hunk selected for that comment, and (iii) a link to the original review discussion (included in the dataset). The annotators read the discussion for nearly every comment, so each label reflects the full discussion.
When multiple categories applied, each annotator selected the category they judged most central to the comment.

\paragraph{Pilot session.} First, authors A1 (three years of Python experience) and A2 (three years of Python experience) independently labeled a pilot set ($N=10$) drawn uniformly at random from the corpus to calibrate decision boundaries, followed by a short calibration session to refine operational rules. Inter-rater reliability on the pilot was measured using Cohen’s Kappa~\citep{cohen_1960} and was calculated as $\kappa=0.49$. During calibration, we also introduced a dedicated \emph{Clarification} category to capture comments that primarily add explanatory context without proposing a concrete code change.

\paragraph{Independent labeling and conflict resolution.} After the pilot session, A1 and A2 independently labeled the remaining corpus. Order of the items was randomized per annotator to mitigate order effects, and each item received exactly one label from Table~\ref{tab:comment_taxonomy}. Inter-rater agreement between A1 and A2 before any conflict resolution was $\kappa=0.56$, indicating moderate agreement~\citep{landis_koch_1977}. Of the 154 initial disagreements, 56 (36.4\%) involved one annotator assigning the \textit{Actionable} label and the other assigning \textit{Question} (20), \textit{Clarification} (18), or \textit{Redundant} (18). The two annotators then discussed each disagreement in a structured reconciliation pass and revised their labels where they reached consensus. After this discussion, and before the third author was involved, their labels agreed at $\kappa=0.98$. Remaining unresolved cases were adjudicated in a conflict-resolution meeting, with the third author (A3; 10+ years of empirical software engineering experience) serving as the final arbiter when consensus could not be reached.

\subsection{Context Granularity Evaluation}
\label{sec:methodology_rq1}

To evaluate the impact of contextual depth and model reasoning on the detection of code review comment smells, we compared 12 configurations. This experiment investigates three primary variables: the scope of the provided context $(\mathcal{C})$, the model's output strategy, and a heuristic-based conditional trigger for extended context $(BoW)$. All configurations use the same nine category definitions (Table~\ref{tab:comment_taxonomy}).
\subsubsection{Context Levels $(\mathcal{C})$}
We compare four levels of context, from the diff hunk alone to other comment threads in the same PR:

\begin{itemize}
    \item \emph{Diff-Only $(\mathcal{C}_\text{diff} )$:} The baseline context level. The model receives the target review comment and the specific diff hunk it references. A newly posted comment rarely has a complete reply thread yet, so this is the context a tool usually has.

    \item \emph{Add-Thread $(\mathcal{C}_\text{thread})$:} Extends $\mathcal{C}_\text{diff}$ by including the full conversational reply thread associated with the target comment to provide temporal and social context.

\item \emph{Add-PR-All $(\mathcal{C}_\text{pr-all})$:} Represents the wider PR--level context including $\mathcal{C}_\text{thread}$. ``All'' refers to all threads that the comment's author started on the same revision, not to every thread in the PR. The input consists of the target comment thread, its associated diff hunk, and all other comment threads on the same revision (patch set) of the PR started by the same comment author, excluding threads on the commit message. To avoid introducing unnecessary noise, the diff context for each of these threads is drawn from the diff hunk that thread's comment is attached to and truncated to five lines on each side of its commented span. This window lies within the vicinity of 1--10 lines in which \citet{predicting_usefulness_of_code_review_comments_rahman} consider a code change to be related to a comment.

    \item \emph{Add-PR-5 ($\mathcal{C}_\text{pr-5}$):} A targeted global context configuration. In addition to $\mathcal{C}_\text{thread}$, the model is provided with the top five other comment threads (using the same diff hunk truncation in $\mathcal{C}_\text{pr-all}$) from the same revision, filtered to be started by the same comment author, and ranked by the BM25 similarity between the 10 lines on each side of each thread's commented span and the same window around the target comment. We rank on a wider window than we provide to the model because BM25 matches on shared tokens, and five lines often contain too few of them. Threads whose comment cannot be located in a diff hunk are not ranked and are placed after the ranked ones. We limit the input to five threads because LLM performance drops when relevant information is buried in a long input~\citep{contextdilution-lost-in-the-middle} or when the input contains irrelevant context~\citep{shi2023large}.
\end{itemize}

\subsubsection{Output Configurations}
We evaluate two distinct prompting strategies to assess the utility of explicit reasoning in the classification process:

\begin{itemize}
    \item \emph{Standard Prediction:} A direct classification approach where the model is constrained to output only the predicted label.

    \item \emph{Chain-of-Thought Classification:} An approach where the model is prompted to generate a rationale for its classification prior to providing the final label.
\end{itemize}

\subsubsection{Conditional Context Strategy $(BoW)$}
Comments may refer to other comments within the same thread or across different threads. We expect PR-level context to be most useful in the latter case. For the configurations $\mathcal{C}_\text{pr-all}$ and $\mathcal{C}_\text{pr-5}$, we therefore introduce a conditional trigger labeled bag-of-words $(BoW)$. Under this strategy, the extended PR-level context is only included if the target comment contains specific referential keywords\footnote{the full list of keywords can be found in the replication package.} (e.g., \textit{``ditto''}, \textit{``same here''}, \textit{``already mentioned''}). If $BoW$ is disabled, the extended context is provided unconditionally for every instance. When the trigger does not fire, the model still receives the PR-level prompt, which describes how to use PR context, but without any PR context.

A list of all configurations can be seen in Table \ref{tab:ablation_matrix}.

\begin{table}[htb]
\centering
\caption{Experimental Configuration Matrix. $\mathcal{C}_\text{diff}$ includes the comment and its diff hunk. $\mathcal{C}_\text{thread}$ adds the reply thread. $\mathcal{C}_\text{pr-all}$ and $\mathcal{C}_\text{pr-5}$ further include all or up to five other threads started by the same author on the same revision, respectively.}\label{tab:ablation_matrix}
    \begin{tabular}{lcc}
        \toprule
        \textbf{Context} & \textbf{Chain-of-Thought} & \textbf{Bag-of-Words} \\
        \midrule
        $\mathcal{C}_\text{diff}$   & \xmark& N/A \\
        $\mathcal{C}_\text{diff}$   & \cmark& N/A \\
        \midrule
        $\mathcal{C}_\text{thread}$ & \xmark& N/A \\
        $\mathcal{C}_\text{thread}$ & \cmark& N/A \\
        \midrule
        $\mathcal{C}_\text{pr-all}$ & \xmark& \xmark\\
        $\mathcal{C}_\text{pr-all}$ & \xmark& \cmark\\
        $\mathcal{C}_\text{pr-all}$ & \cmark& \xmark\\
        $\mathcal{C}_\text{pr-all}$ & \cmark& \cmark\\
        \midrule
        $\mathcal{C}_\text{pr-5}$   & \xmark& \xmark\\
        $\mathcal{C}_\text{pr-5}$   & \xmark& \cmark\\
        $\mathcal{C}_\text{pr-5}$   & \cmark& \xmark\\
        $\mathcal{C}_\text{pr-5}$   & \cmark& \cmark\\
        \bottomrule
    \end{tabular}
\end{table}

\paragraph{Model selection and configuration.} We conduct our experiments using LLMs as the classifier. In order to cover a wide range of LLM families, we selected three candidates: GPT-5-mini \citep{openai_gpt5_mini}, LLaMA-3.3-70B-Instruct \citep{meta_llama_3.3_70b_instruct}, and DeepSeek-V4-Pro \citep{deepseek_v4_pro}. Our criteria for this selection were: (1) covering both open- and closed-weight models, (2) representing different model families and training objectives, (3) selecting models that are widely adopted and practically accessible for evaluation, (4) selecting models with compatible licensing and reproducibility. \emph{GPT-5-mini} is a compact reasoning-capable model served via a managed API, chosen for robust instruction following and stable structured outputs. \emph{LLaMA-3.3-70B-Instruct} is an open-weights instruction-tuned model, included as a reproducible baseline with strong general-purpose instruction following and practical performance on code-adjacent text tasks (which we refer to as LLaMA-3.3 from here on out). \emph{DeepSeek-V4-Pro} is an open-weights reasoning-focused model, selected for its strong semantic reasoning on code review--related text classification. To decrease the variability in our results, we set the temperature to 0.0 for LLaMA-3.3 and DeepSeek-V4-Pro. Because GPT-5-mini does not allow for temperature specification \citep{openai_gpt5_mini_API}, and to further mitigate the stochastic nature of all models, we perform all experiments five times and report the median performance. We accessed all three models through Microsoft Azure deployments and built the prompts with DSPy 3.1.3~\citep{dspy}. We did not set a reasoning effort for GPT-5-mini or a thinking mode for DeepSeek-V4-Pro, so both models used their deployment's default.

\paragraph{Prompt Design.} We adopt DSPy, a prompt-engineering framework, as the foundation for constructing LLM prompts. We define our classification task via declarative DSPy Signatures \citep{dspy}. These signatures formally specify the tasks the model is expected to accomplish: each configuration in Table \ref{tab:ablation_matrix} is mapped to a signature. For example, a simplified version of the signature for $\mathcal{C}_\text{diff}$ can be seen in Listing \ref{lst:dspy-module}.

This signature includes the task description, the input fields, and the output fields, along with the categories of CRCs in the taxonomy. DSPy generates the prompt from the signature, so all three models receive prompts built the same way instead of a prompt hand-written for each model. Our code, including the DSPy signatures, and the labeled dataset are available in our replication package\footnote{\url{https://doi.org/10.6084/m9.figshare.35234923}}.

\begin{lstlisting}[style=dspy, caption={Simplified DSPy signature for $\mathcal{C}_\text{diff}$}, label={lst:dspy-module}]
from typing import Literal
from dspy import Signature, InputField, OutputField

CATEGORIES = Literal[
    "Incorrect", "Vague",
    "Redundant", "Unrelated",
    "Toxic", "Praise",
    "Actionable", "Question",
    "Clarification"
]

TAXONOMY = """
Incorrect: Claims a specific problem in the code, but that claim is false for the current patch.
...
"""

class DiffOnlySmell(Signature):
    '''Classify the given comment into one of the label categories using only the diff.
    The comment should be classified according to the taxonomy defined above.'''
    comment: str = InputField(description="Code review comment to be classified.")
    diff: str = InputField(description="Diff of the code change. Includes a region delimited by [COMMENT] and [/COMMENT] signifying the place in the code the comment is talking about.")
    label: CATEGORIES = OutputField(description="Label given to the comment. It is based on the following taxonomy: " + TAXONOMY)
\end{lstlisting}

\subsection{Exemplar Selection}\label{sec:methodology_rq2}
In this research question, we investigate the impact of different few-shot exemplar selection methods on classification performance.

We isolate the effect of the selection mechanism for few-shot prompting by comparing a static, human-engineered set of nine exemplars (one for each category in the taxonomy) against a dynamic, BM25-based retrieval method. We verified that none of the nine manually selected exemplars appeared in the PR-level context provided during evaluation.

BM25 retrieves exemplars from our labeled dataset, so a comment under evaluation must not appear in the pool it retrieves from. We therefore split the dataset, excluding the manually selected exemplars, into four folds stratified by label to preserve class distributions. For each fold, the exemplar pool is the union of the other three folds and the manually selected exemplars. For each CRC in the currently evaluated fold, we form a BM25 query from its comment text, reply thread, PR-level context, and diff hunk, and score every exemplar in the pool against this query. Exemplars whose comments already appear in the CRC's PR-level context are excluded from the pool for that CRC. Otherwise, the model could read the label of a context thread from its exemplar, which would give it an unfair advantage. For example, a \textit{``ditto''} comment usually shares the label of the thread it repeats, so seeing that thread as a labeled exemplar would leak the answer. The top-9 exemplars by BM25 score are given to the model. Each exemplar is given at the $\mathcal{C}_\text{diff}$ context level, consisting of its comment, its label, and its diff hunk, which is truncated to five lines on each side of the commented span, as for PR-level context.
We use this reduced context for exemplars to limit the effects of context dilution~\citep{contextdilution-lost-in-the-middle}.

\subsection{Contextual RAG Evaluation}\label{sec:methodology_rq3}
To evaluate whether augmenting the language model with project-specific external knowledge improves the detection of inline CRC smells, we employ a Retrieval-Augmented Generation (RAG) framework. This framework specifically targets the retrieval of organizational and project-level knowledge that is often implicit in code reviews. For example, whether a reviewer's claim is \textit{Incorrect} may depend on a contributor guideline or on a feature's design in its specification, neither of which appears in the diff.

\paragraph{Knowledge Base:}
For our external knowledge source, we utilize two documentation sources of the OpenStack Nova project: the \textit{OpenStack Nova Documentation}\footnote{\url{https://docs.openstack.org/nova/latest/}} and the \textit{OpenStack Nova Specifications}\footnote{\url{https://specs.openstack.org/openstack/nova-specs/}}. The documentation covers the project's contributor guidelines, coding standards, and technical reference, while the specifications are the design proposals for features planned in each release. Both sources are stored in git repositories\footnote{\url{https://opendev.org/openstack/nova.git}}\textsuperscript{,}\footnote{\url{https://opendev.org/openstack/nova-specs.git}} in reStructuredText (RST) files. There are two releases of the Nova project that cover the date span of the comments we are classifying: \texttt{rocky} and \texttt{stein}. Both of these releases have separate specifications and developer documentation. The specifications repository keeps each release's specifications in a separate directory on a single branch, while the developer documentation repository keeps one version of the documentation per release branch. For each release, we retrieve the latest version of this documentation and create a separate RAG instance with the same method described below.

\paragraph{Filtering:} We manually check whether each file contains information that would be relevant in a code review context and exclude the files that do not fit this description. For example, we removed the \texttt{index.rst} files, which only index the pages in the documentation but do not hold important information for CRC classification on their own. A list of excluded files can be found in the replication package.

\paragraph{Chunking:} We split each RST file at its section headings, at every heading level, so that each chunk holds the text between one heading and the next. We render each chunk to HTML and extract its plain text, which removes the RST markup. Each chunk is prefixed with its section title and the source file's path to preserve context.

\paragraph{Indexing:} We embed each chunk to a 1024-dimensional vector using the \texttt{BGE-M3} embedding model \citep{bge-m3}.

\paragraph{Retrieval:} We query the appropriate RAG instance based on the \texttt{comment\_date} field of each comment instance: comments made before the Stein release (10 April 2019) use the Rocky instance and later comments use the Stein instance. We incorporate the commit message, the diff hunk (10 lines on each side of the commented span), the comment, and the reply thread in the query, truncating the commit message and the reply thread to their first 600 characters. We encode this query using the same BGE-M3 embedder and use cosine similarity to retrieve top-5 items from the indexed knowledge base. These retrieved passages from the Nova documentation are injected into the LLM prompt signature. We operate on $\mathcal{C}_\text{pr-all}$ context level, with chain-of-thought output and bag-of-words trigger employed. By comparing the macro-$F_1$ scores of these against the identical configuration without retrieval augmentation ($\mathcal{C}_\text{pr-all}$, CoT, BoW), we isolate the value of project-level documentation retrieval's effects.

\subsection{Practitioner Survey}\label{sec:methodology_survey}

Related to RQ4, we want to know about the perception of software practitioners about the taxonomy of CRC smells. For this purpose, we designed and deployed a survey titled \emph{Survey on Code Review Comment Smells}, targeting software practitioners who actively take part in the code review process, following the guidelines from \citet{kitchenham_pfleeger_survey}. The aims of conducting this survey are:

\begin{itemize}
    \item To evaluate if the definitions of the CRC categories are acceptable to software practitioners, and whether they consider the taxonomy as a whole a sound way to categorize code review comments.
    \item To learn how often practitioners encounter each CRC category during the code review process.
    \item To get experts' opinion on how each CRC category impacts the code review process, and thereby to check our treatment of certain categories (notably \emph{Praise}) as smells.
    \item To assess whether the taxonomy transfers to code review comments generated by automated review bots and agents, and which categories practitioners expect such tools to produce.
    \item To identify the tooling use cases built on the taxonomy that practitioners would find valuable.
\end{itemize}

\paragraph{Instrument.} The survey is a self-administered web questionnaire of four parts and takes approximately 15 minutes to complete. Part~1 states the purpose of the study, introduces the notion of CRC smells and the nine-category taxonomy, identifies the research group conducting the study, and then collects explicit consent for the inclusion of the respondent's answers in the published results together with the demographic items. We collect four demographic items: the respondent's current job title (open-ended), the number of years they have worked in the software industry (0--2, 3--5, 6--8, 9--12, 13+), the number of code reviews they receive about their code in a month (0, 1--5, 6--10, 11--20, 21--40, more than 40) and the number of times they perform code review on others' code in a month (0, 1--5, 6--10, 11--20, 21--40, more than 40). The years in industry describe each respondent's general experience. The two review counts show how often they take part in code review as an author and as a reviewer, and let us check that respondents take part in code review regularly rather than occasionally.

Part~2 concerns the taxonomy as applied to human-written comments. Respondents are shown the full taxonomy table (Table~\ref{tab:comment_taxonomy}) with the definition of every category, and then answer three matrix questions in which all nine categories are rated on a common five-point scale: (1) agreement with the definition of each category (\emph{Strongly Disagree}--\emph{Strongly Agree}); (2) how often they encounter comments of each category (\emph{Never}--\emph{Always}); and (3) how each category impacts the code review process (\emph{Strongly Negatively}--\emph{Strongly Positively}). The section closes with a binary question (Q10) on whether categorizing code review comments according to this taxonomy is a good idea, followed by an open-ended prompt (Q11) asking respondents who answer negatively to explain their reasoning and to name categories they would add or remove.

Part~3 repeats the exercise for comments produced by automated reviewers. Motivated by the emergence of automated code review agents such as GitHub Copilot\footnote{\url{https://github.com/features/copilot/agents}}, respondents rate, again on matrix questions covering all nine categories, (1) how likely a bot or agent is to generate a comment of each category (\emph{Never}--\emph{Always}) and (2) how a bot/agent-generated comment of each category would affect the code review process (\emph{Strongly Negatively}--\emph{Strongly Positively}). As in Part~2, a binary question (Q14) asks whether the taxonomy is a good fit for categorizing bot- or agent-generated comments, with an open-ended follow-up question (Q15) if they do not think that the taxonomy is a good fit.

Part~4 first asks whether the respondent's company takes preventative actions against low-quality code review comments (Q16) and, if so, which ones (Q17, open-ended). It then targets interest in tooling based on our taxonomy. Participants are asked (Q18), using a select-all-that-apply format, whether they would be interested in using two automated tools based on our taxonomy: (1) a \emph{formative} tool that classifies code review comments in real time and gives the reviewer constructive feedback, optionally including a repaired version of the comment; and (2) a \emph{retrospective} tool that classifies already-published comments across a codebase in order to analyze reviewer behavior over a project's history. An open-ended question (Q19) then invites additional use cases we may not have anticipated.

\paragraph{Ethics and incentives.} \surveyedit{We submitted Bilkent University's \emph{Staff Application Form for Experiments with Human Participants} for this survey, and the Bilkent University Human Research Ethics Committee approved the study (application no.~894) at its meeting of 7 September 2026 (meeting no.~\.{I}AEK\_2026\_09\_07\_01), before data collection began.} Participation is voluntary and conditional on explicit consent, and respondents are asked to complete the questionnaire only once. Email addresses are collected solely to administer the incentive and to share the findings with respondents; they are not stored with the analyzed responses nor distributed. As an incentive, we raffle two \$100 Amazon gift cards among the respondents, and we commit to sharing the findings of the survey with them. All reported results are anonymized.

\paragraph{Piloting.} We first pilot the survey with two industry practitioners (5+ years and 3+ years of experience, respectively) to refine the survey and to validate the survey's ability to answer our research question.

\paragraph{Participants.} We target software practitioners (e.g., developers, team leads, QA engineers) who actively participate in code review. Recruitment proceeds through the authors' professional and personal networks, and wider outreach through a public link to the questionnaire distributed over professional platforms. Because anyone with the public link could respond, we do not know how many practitioners saw the invitation and cannot report a response rate. Appendix~\ref{app:survey} gives the wording of every question.

\paragraph{Analysis.} For each of the five matrix questions we report the per-category distribution of responses on the five-point scale, summarized as stacked bar charts that diverge from the neutral midpoint for agreement and impact. The primary indicator of taxonomy acceptability is definition agreement. Encounter frequency and perceived impact are reported jointly, since a category that is both frequent and perceived negatively is the one most worth detecting automatically. For each smell, we also count respondents who encounter it at least sometimes and rate its impact negatively. We compare the human-comment ratings from Part~2 against the bot/agent ratings from Part~3 category by category, to identify where the two differ. For instance, we check whether practitioners expect automated reviewers to be disproportionately prone to particular smells. The two binary taxonomy-endorsement items are reported as proportions.

Two authors independently grouped job titles by role and used open coding to analyze the four open-ended questions on human comments (Q11), automated reviewers (Q15), company practices (Q17), and additional uses for tools (Q19). Q11, Q15 and Q17 were follow-ups meant for respondents who gave a particular answer to the preceding question, but other respondents also answered them. We analyzed every written answer, whatever the response to the preceding question. For each question, the authors first summarized the distinct ideas in each answer, then assigned open codes to the ideas and grouped related codes into candidate themes. They then compared their analyses and revisited the original responses to agree on the final codes and themes. A response could contribute to several themes. We counted each respondent once per code or theme within a question. The replication package links the responses to their codes and themes.

\section{Results}\label{sec:results}
This section reports our classification results and answers the research questions. Each subsection is reserved for one of the research questions we have posed.

\subsection{RQ1: Effects of Context Granularity}
\label{sec:results_rq1}
Table \ref{tab:rq1-result-table} shows the median macro-F1 scores for each configuration of each model tested. Table~\ref{tab:rq1-mean-std-dev} reports the corresponding means and standard deviations. The results show that GPT-5-mini consistently performs better at code review comment smell classification than LLaMA-3.3 and DeepSeek-V4-Pro in terms of macro-F1 score.

\begin{table}[htbp]
    \caption{Median macro-F1 scores for each RQ1 configuration (CoT: Chain of Thought was used, BoW: bag-of-words trigger was employed). Bold marks the highest median within each context level.}\label{tab:rq1-result-table}
    \small
    \centering
    \begin{tabular}{lccccc}
        \toprule
        \textbf{Context} & \textbf{CoT} & \textbf{BoW} & \makecell{\textbf{Macro-F1} \\ GPT-5-mini} & \makecell{\textbf{Macro-F1} \\ LLaMA-3.3} & \makecell{\textbf{Macro-F1} \\ DeepSeek-V4-Pro} \\
        \midrule
        $\mathcal{C}_\text{diff}$ & \xmark& N/A & \textbf{0.4244} & 0.3580 & 0.3753 \\
        $\mathcal{C}_\text{diff}$ & \cmark& N/A & \textbf{0.4244} & 0.3908 & 0.4167 \\
        \midrule
        $\mathcal{C}_\text{thread}$ & \xmark& N/A & \textbf{0.4521} & 0.3592 & 0.3634 \\
        $\mathcal{C}_\text{thread}$ & \cmark& N/A & 0.4391 & 0.4221 & 0.4165 \\
        \midrule
        $\mathcal{C}_\text{pr-5}$ & \xmark& \xmark& 0.4418 & 0.3367 & 0.3540 \\
        $\mathcal{C}_\text{pr-5}$ & \xmark& \cmark& \textbf{0.4472} & 0.3689 & 0.3936 \\
        $\mathcal{C}_\text{pr-5}$ & \cmark& \xmark& 0.4273 & 0.3869 & 0.3983 \\
        $\mathcal{C}_\text{pr-5}$ & \cmark& \cmark& 0.4364 & 0.4234 & 0.4027 \\
        \midrule
        $\mathcal{C}_\text{pr-all}$ & \xmark& \xmark& 0.4334 & 0.3414 & 0.3574 \\
        $\mathcal{C}_\text{pr-all}$ & \xmark& \cmark& \textbf{0.4760} & 0.3694 & 0.3927 \\
        $\mathcal{C}_\text{pr-all}$ & \cmark& \xmark& 0.4269 & 0.3879 & 0.3976 \\
        $\mathcal{C}_\text{pr-all}$ & \cmark& \cmark& 0.4515 & 0.3907 & 0.4076 \\
        \bottomrule
    \end{tabular}
\end{table}

\begin{table}[hb]
    \caption{Mean and standard deviations of macro-F1 scores for each RQ1 configuration (CoT: Chain of Thought was used, BoW: bag-of-words trigger was employed).}\label{tab:rq1-mean-std-dev}
    \small
    \centering
    \begin{tabular}{llccc}
        \toprule
        \textbf{Context} & \textbf{CoT} - \textbf{BoW} & \makecell{\textbf{\makecell{Mean \\ Std. Dev}} \\ GPT-5-mini} & \makecell{\textbf{\makecell{Mean \\ Std. Dev}} \\ LLaMA-3.3} & \makecell{\textbf{\makecell{Mean \\ Std. Dev}} \\ DeepSeek-V4-Pro} \\
        \midrule
        $\mathcal{C}_\text{diff}$ & \xmark\ - N/A & \makecell{0.4244 $\pm$ 0.0173} & \makecell{0.3594 $\pm$ 0.0042} & \makecell{0.3754 $\pm$ 0.0153} \\
        $\mathcal{C}_\text{diff}$ & \cmark\ - N/A & \makecell{0.4191 $\pm$ 0.0219} & \makecell{0.3921 $\pm$ 0.0113} & \makecell{0.4132 $\pm$ 0.0198} \\
        \midrule
        $\mathcal{C}_\text{thread}$ & \xmark\ - N/A & \makecell{0.4521 $\pm$ 0.0107} & \makecell{0.3595 $\pm$ 0.0049} & \makecell{0.3666 $\pm$ 0.0063} \\
        $\mathcal{C}_\text{thread}$ & \cmark\ - N/A & \makecell{0.4425 $\pm$ 0.0090} & \makecell{0.4194 $\pm$ 0.0156} & \makecell{0.4219 $\pm$ 0.0217} \\
        \midrule
        $\mathcal{C}_\text{pr-5}$ & \xmark\ - \xmark& \makecell{0.4321 $\pm$ 0.0230} & \makecell{0.3383 $\pm$ 0.0053} & \makecell{0.3519 $\pm$ 0.0090} \\
        $\mathcal{C}_\text{pr-5}$ & \xmark\ - \cmark& \makecell{0.4404 $\pm$ 0.0186} & \makecell{0.3675 $\pm$ 0.0066} & \makecell{0.3916 $\pm$ 0.0062} \\
        $\mathcal{C}_\text{pr-5}$ & \cmark\ - \xmark& \makecell{0.4293 $\pm$ 0.0123} & \makecell{0.3871 $\pm$ 0.0222} & \makecell{0.4020 $\pm$ 0.0095} \\
        $\mathcal{C}_\text{pr-5}$ & \cmark\ - \cmark& \makecell{0.4424 $\pm$ 0.0224} & \makecell{0.4195 $\pm$ 0.0179} & \makecell{0.4050 $\pm$ 0.0116} \\
        \midrule
        $\mathcal{C}_\text{pr-all}$ & \xmark\ - \xmark& \makecell{0.4341 $\pm$ 0.0041} & \makecell{0.3400 $\pm$ 0.0043} & \makecell{0.3571 $\pm$ 0.0022} \\
        $\mathcal{C}_\text{pr-all}$ & \xmark\ - \cmark& \makecell{0.4673 $\pm$ 0.0191} & \makecell{0.3678 $\pm$ 0.0060} & \makecell{0.3893 $\pm$ 0.0137} \\
        $\mathcal{C}_\text{pr-all}$ & \cmark\ - \xmark& \makecell{0.4242 $\pm$ 0.0145} & \makecell{0.3877 $\pm$ 0.0060} & \makecell{0.4029 $\pm$ 0.0108} \\
        $\mathcal{C}_\text{pr-all}$ & \cmark\ - \cmark& \makecell{0.4449 $\pm$ 0.0153} & \makecell{0.3956 $\pm$ 0.0262} & \makecell{0.4056 $\pm$ 0.0183} \\
        \bottomrule
    \end{tabular}
\end{table}

For the $\mathcal{C}_\text{diff}$ context level, incorporating chain-of-thought output results in comparable results for GPT-5-mini. It additionally improves performance for LLaMA-3.3 and DeepSeek-V4-Pro. Increasing the context level to $\mathcal{C}_\text{thread}$ improves the classification performance of GPT-5-mini and LLaMA-3.3 both without and with chain-of-thought output although the gain for LLaMA-3.3 is marginal without chain-of-thought (0.3580 $\rightarrow$ 0.3592). DeepSeek-V4-Pro does not benefit from the additional reply thread context and suffers slight performance degradation. Its best result is at $\mathcal{C}_\text{diff}$ with chain-of-thought (0.4167). At $\mathcal{C}_\text{thread}$ level, chain-of-thought output lowers GPT-5-mini's performance (0.4521 $\rightarrow$ 0.4391).

Increasing the given context further does not improve performance. Without the bag-of-words trigger, both $\mathcal{C}_\text{pr-5}$ and $\mathcal{C}_\text{pr-all}$ score below $\mathcal{C}_\text{thread}$ in all twelve pairings (both PR-level contexts, with and without chain-of-thought, for all three models). At $\mathcal{C}_\text{pr-5}$ level, both chain-of-thought output and the bag-of-words trigger improve the performance of LLaMA-3.3 and DeepSeek-V4-Pro, and both models peak with the two combined (0.4234 and 0.4027). However, using chain-of-thought output lowers the performance of GPT-5-mini, which peaks with the bag-of-words trigger alone (0.4472).

Comparing the two PR-level contexts, $\mathcal{C}_\text{pr-all}$ scores higher than $\mathcal{C}_\text{pr-5}$ in 7 of 12 pairings. Most differences are small (median absolute difference 0.0041) and do not exceed the run-to-run standard deviations of both configurations. The exceptions are GPT-5-mini and LLaMA-3.3: GPT-5-mini gains 0.0288 at $\mathcal{C}_\text{pr-all}$ without chain-of-thought and with the bag-of-words trigger, reaching its highest median (0.4760), whereas LLaMA-3.3 loses 0.0327 from its highest median at $\mathcal{C}_\text{pr-5}$ (0.4234) with both chain-of-thought and the bag-of-words trigger. Neither gap comes from the additional context. With the bag-of-words trigger, the prompts at the two context levels differ for only six of the 448 comments, and exchanging the predictions for those 6 comments changes macro-F1 by at most 0.0022. The rest of each gap, and of the two peaks, therefore comes from run-to-run variation: 11--14\% of predictions change between runs with identical prompts.

Median macro-F1 was higher with the bag-of-words trigger than without it in all six comparisons for PR-5 and all six for PR-all. It gives PR-level context to only 15 of the 344 comments that have any, so this gain comes from withholding PR-level context from the other 329. Of the 15 comments, 12 are \textit{Actionable} comments that refer to another thread (e.g., ``ditto''). Considering all 15 comments, the context helps: compared with $\mathcal{C}_\text{thread}$, the number classified correctly rises in 10 of the 12 PR-level pairings, for example from 0.2 to 5.8 on average over five runs for GPT-5-mini at $\mathcal{C}_\text{pr-all}$ without chain-of-thought. For DeepSeek-V4-Pro without chain-of-thought, the average number of correctly classified comments drops from 2.8 with the reply thread alone to 2.0 at both PR-level contexts. Because these comments make up 3\% of the dataset, the gain is too small to separate from run-to-run variation in overall macro-F1.

The bag-of-words trigger therefore mainly reduces the loss that PR-level context causes for the other comments. The fairer comparison for the gated configurations is $\mathcal{C}_\text{thread}$ with the same output strategy. Against it, the gated configurations score higher in seven of the 12 pairings and lower in the other five, and the differences go beyond the run-to-run standard deviations of both configurations in both directions (e.g., $+0.0302$ for DeepSeek-V4-Pro at $\mathcal{C}_\text{pr-5}$ without chain-of-thought, $-0.0314$ for LLaMA-3.3 at $\mathcal{C}_\text{pr-all}$ with chain-of-thought).

\begin{figure}[htb]
    \centering
    \includegraphics[width=0.90\linewidth]{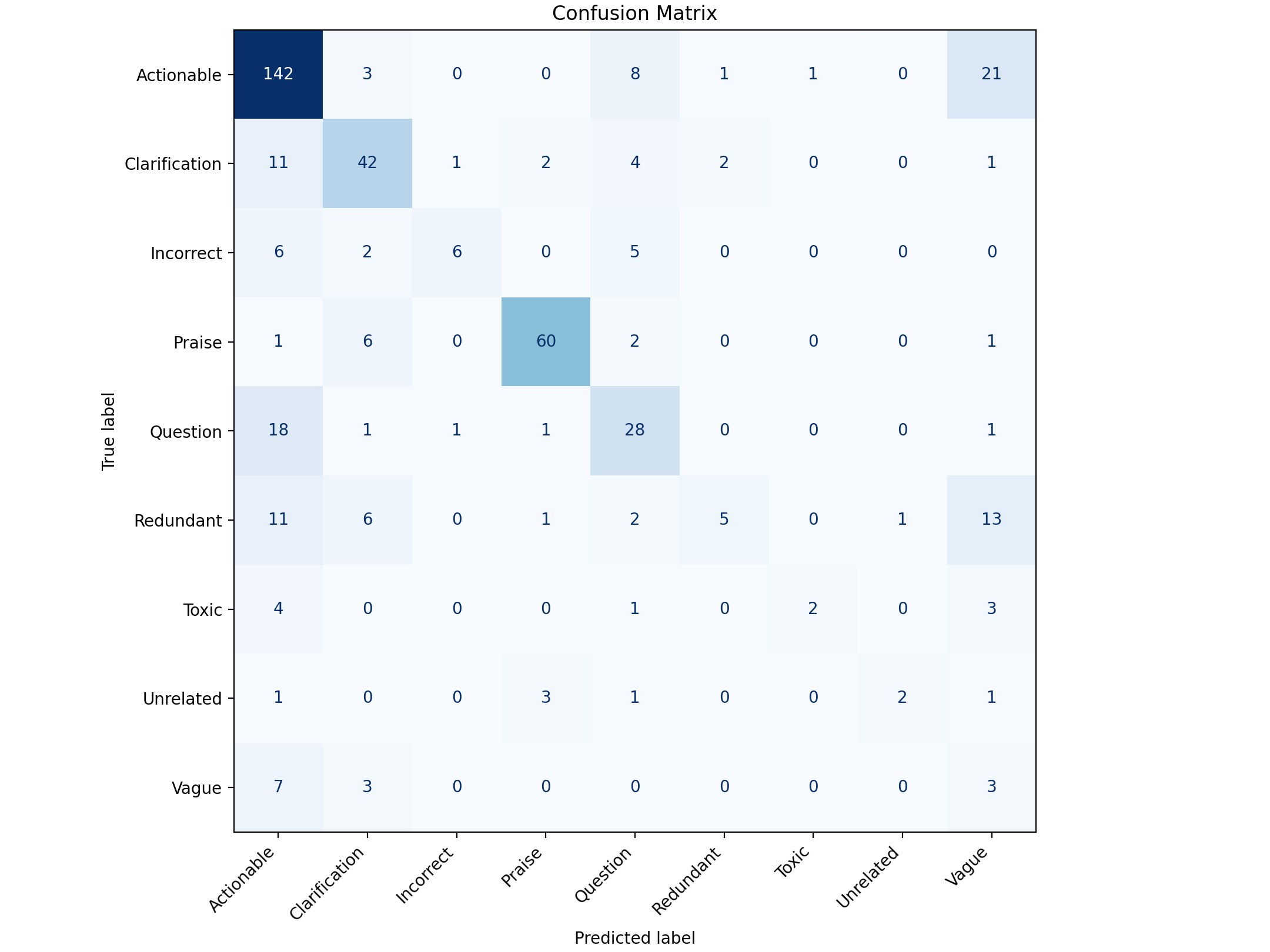}
    \caption{Confusion matrix for the median GPT-5-mini, $\mathcal{C}_\text{pr-all}$, CoT = False, BoW = True run.}\label{fig:rq1-pr-all-confusion-matrix}
\end{figure}

\begin{figure}[htb]
    \centering
    \includegraphics[width=0.90\linewidth]{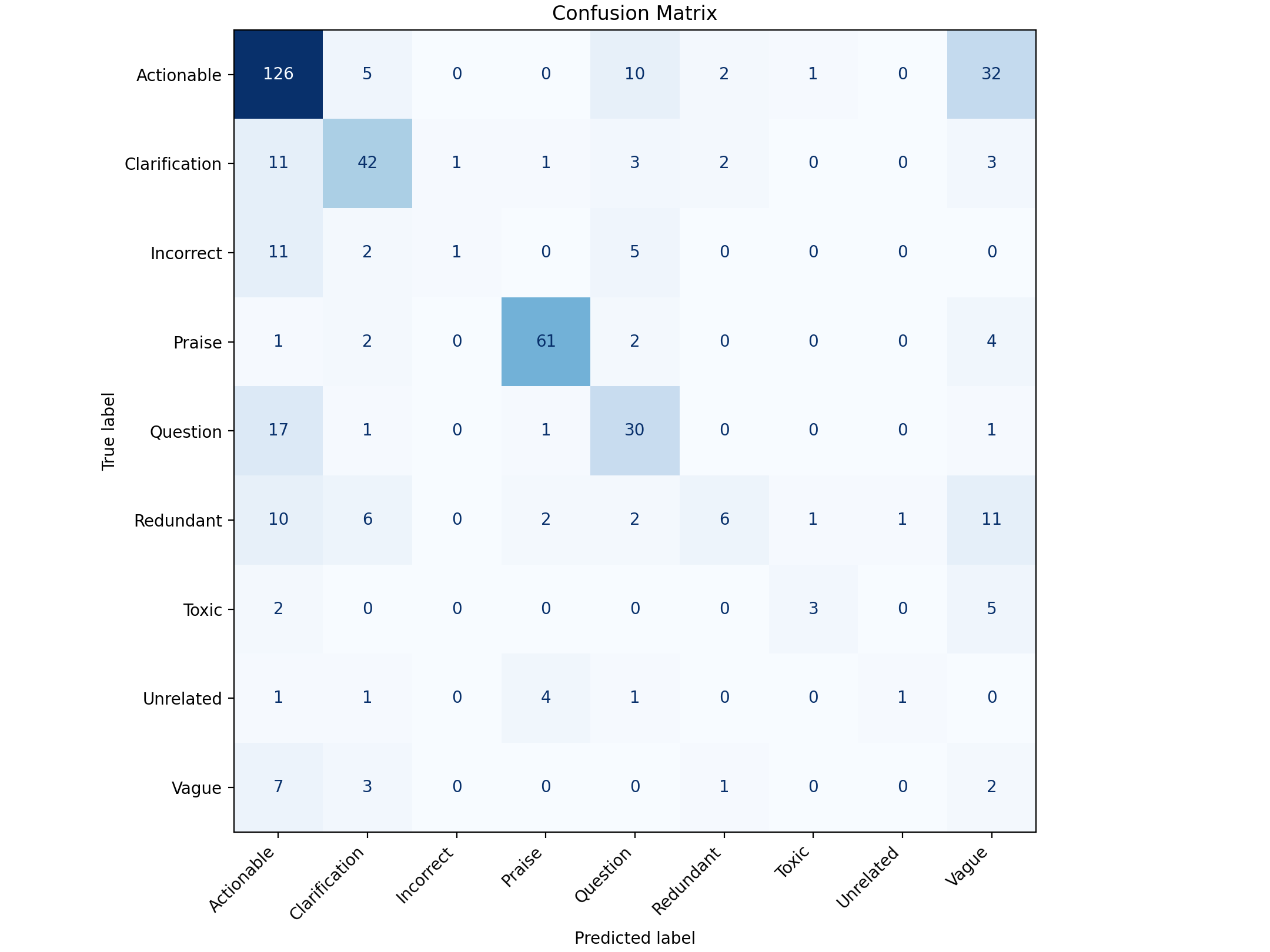}
    \caption{Confusion matrix for the median GPT-5-mini diff-only run ($\mathcal{C}_\text{diff}$, CoT = False).}\label{fig:rq1-diff-confusion-matrix}
\end{figure}

Figures~\ref{fig:rq1-pr-all-confusion-matrix} and~\ref{fig:rq1-diff-confusion-matrix} show the GPT-5-mini runs for the $\mathcal{C}_\text{pr-all}$ (CoT = False, BoW = True) and $\mathcal{C}_\text{diff}$ (CoT = False) configurations. The first is GPT-5-mini's best-performing configuration and the second is its counterpart at the $\mathcal{C}_\text{diff}$ context level. Most of the gain between them comes from \textit{Incorrect} and \textit{Actionable} comments. With the diff alone, the model correctly identified only one of 19 \textit{Incorrect} comments and 126 of 176 \textit{Actionable} comments. The corresponding counts in the PR-level run were 6 and 142. Part of the \textit{Actionable} gain comes from the comments that refer to another thread, discussed above. The other categories changed by at most two comments; for example, the count for \textit{Question} fell from 30 to 28 out of 50. In the $\mathcal{C}_\text{pr-all}$ run, none of the 19 \textit{Incorrect} comments received any other PR threads as input, so the gain for \textit{Incorrect} comes from the reply thread. The diff-only and reply-thread runs of GPT-5-mini confirm this: across the five runs per configuration, GPT-5-mini correctly identified 1--2 of the 19 \textit{Incorrect} comments with the diff alone and 4--6 with replies (the median run of these configurations correctly classified 1 and 5, respectively).

Even in the median run of the best RQ1 configuration ($\mathcal{C}_\text{pr-all}$ with GPT-5-mini, CoT = False, BoW = True), the model labeled 13 of the 19 \textit{Incorrect} comments and 10 of the 13 \textit{Vague} comments as useful (\textit{Actionable}, \textit{Question}, or \textit{Clarification}). A tool that warns reviewers when it detects a smell would therefore have let all 23 pass without a warning. Section~\ref{sec:results_rq4} examines how often practitioners encounter these comments and how they rate their impact.

\begin{tcolorbox}[
  breakable,
  colback=gray!5!white,
  colframe=gray!75!black,
  title=Answer to RQ1,
  fonttitle=\bfseries,
  boxrule=0.8pt,
  arc=2pt
]
The reply thread is the most useful additional context. Adding it to the comment and its diff hunk raised median macro-F1 for GPT-5-mini (0.4521) and LLaMA-3.3 (0.4221, with chain-of-thought), whereas DeepSeek-V4-Pro performed best with the diff hunk alone (0.4167, with chain-of-thought). Given to every comment, other threads from the same PR lowered performance in all twelve pairings compared to the corresponding reply thread only configurations. Gating them with the bag-of-words trigger, which provides them to only 15 comments, raised macro-F1 over ungated PR-level context in all twelve pairings, but not consistently over $\mathcal{C}_\text{thread}$ (higher in seven, lower in five). Even so, the best configuration labeled most \textit{Incorrect} and \textit{Vague} comments as useful.
\end{tcolorbox}

\subsection{RQ2: Exemplar Selection Strategies}\label{sec:results_rq2}
Table \ref{tab:rq2-pr-5-median} shows the results of the RQ2 experiments at the $\mathcal{C}_\text{pr-5}$ context level, with chain-of-thought output and bag-of-words trigger employed. Because RQ2 averages macro-F1 over four folds that exclude the manually selected exemplars, and the rarest categories have only one or two examples in each fold, its zero-shot scores are not comparable to those in Table~\ref{tab:rq1-result-table}. For GPT-5-mini and DeepSeek-V4-Pro, manually selected exemplars scored slightly higher than zero-shot prompting ($+0.0054$ and $+0.0115$), although both gains are smaller than the run-to-run standard deviations (Table \ref{tab:rq2-pr-5-mean-std} reports the mean and standard deviation of the macro-F1 scores). For LLaMA-3.3, manual exemplars lowered macro-F1 by 0.0597, more than the run-to-run standard deviation. The BM25-based exemplar selection strategy produces weaker results than both manually selected few-shot and zero-shot prompting for LLaMA-3.3 and DeepSeek-V4-Pro (0.3667 vs.\ 0.3916 zero-shot for DeepSeek-V4-Pro), and performs on par with zero-shot prompting for GPT-5-mini (0.4131 vs.\ 0.4123).

\begin{table}[htbp]
    \caption{Median of 4-fold macro-F1 averages across RQ2 runs (using $\mathcal{C}_\text{pr-5}$ for CRC context level, CoT = True, BoW = True, and $\mathcal{C}_\text{diff}$ for exemplars). Bold marks the best strategy for each model.}\label{tab:rq2-pr-5-median}
    \centering
    \begin{tabular}{lccc}
        \toprule
        \textbf{Model} & \textbf{Zero-Shot} & \textbf{Manual} & \textbf{BM25} \\
        \midrule
        GPT-5-mini & 0.4123 & \textbf{0.4177} & 0.4131 \\
        DeepSeek-V4-Pro & 0.3916 & \textbf{0.4031} & 0.3667 \\
        LLaMA-3.3 & \textbf{0.3702} & 0.3105 & 0.2972 \\
        \bottomrule
    \end{tabular}
\end{table}

\begin{table}[htbp]
    \caption{Per-model mean and sample standard deviation of 4-fold macro-F1 averages across RQ2 runs (using $\mathcal{C}_\text{pr-5}$ for CRC context level, CoT = True, BoW = True, and $\mathcal{C}_\text{diff}$ for exemplars). For each model, bold marks the highest mean and the lowest standard deviation.}\label{tab:rq2-pr-5-mean-std}
    \centering
    \begin{tabular}{lccc}
        \toprule
        \textbf{Model} & \makecell{\textbf{Zero-Shot Mean} \\ \textbf{Zero-Shot Std}} & \makecell{\textbf{Manual Mean} \\ \textbf{Manual Std}} & \makecell{\textbf{BM25 Mean} \\ \textbf{BM25 Std}} \\
        \midrule
        GPT-5-mini & \makecell{0.4152 $\pm$ 0.0179} & \makecell{\textbf{0.4207} $\pm$ \textbf{0.0084}} & \makecell{0.4152 $\pm$ 0.0224} \\
        DeepSeek-V4-Pro & \makecell{0.3940 $\pm$ 0.0174} & \makecell{\textbf{0.4033} $\pm$ \textbf{0.0123}} & \makecell{0.3701 $\pm$ 0.0198} \\
        LLaMA-3.3 & \makecell{\textbf{0.3695} $\pm$ 0.0130} & \makecell{0.3086 $\pm$ 0.0129} & \makecell{0.3009 $\pm$ \textbf{0.0080}} \\
        \bottomrule
    \end{tabular}
\end{table}

Tables~\ref{tab:rq2-thread-median} and~\ref{tab:rq2-thread-mean-std} show the corresponding results at the $\mathcal{C}_\text{thread}$ context level. At this context level, BM25 underperforms zero-shot prompting for all three models, by a margin larger than the run-to-run standard deviations for DeepSeek-V4-Pro and LLaMA-3.3 ($-0.0395$ and $-0.0494$). For GPT-5-mini and DeepSeek-V4-Pro, manually selected exemplars score close to zero-shot prompting ($+0.0036$ and $-0.0134$). As at $\mathcal{C}_\text{pr-5}$, both differences are smaller than the run-to-run standard deviations, so manual exemplars give neither model a reliable benefit. For LLaMA-3.3, zero-shot continues to outperform both few-shot strategies, consistent with $\mathcal{C}_\text{pr-5}$ results. However, at this level BM25 (0.3340) outperforms manual selection (0.3184).

\begin{table}[htbp]
    \caption{Median of 4-fold macro-F1 averages across RQ2 runs (using $\mathcal{C}_\text{thread}$ for CRC context level, CoT = True, and $\mathcal{C}_\text{diff}$ for exemplars). Bold marks the best strategy for each model.}\label{tab:rq2-thread-median}
    \centering
    \begin{tabular}{lccc}
        \toprule
        \textbf{Model} & \textbf{Zero-Shot} & \textbf{Manual} & \textbf{BM25} \\
        \midrule
        GPT-5-mini & 0.4084 & \textbf{0.4120} & 0.4048 \\
        DeepSeek-V4-Pro & \textbf{0.4003} & 0.3869 & 0.3608 \\
        LLaMA-3.3 & \textbf{0.3834} & 0.3184 & 0.3340 \\
        \bottomrule
    \end{tabular}
\end{table}

\begin{table}[htbp]
    \caption{Per-model mean and sample standard deviation of 4-fold macro-F1 averages across RQ2 runs (using $\mathcal{C}_\text{thread}$ for CRC context level, CoT = True, and $\mathcal{C}_\text{diff}$ for exemplars). For each model, bold marks the highest mean and the lowest standard deviation.}
    \label{tab:rq2-thread-mean-std}
    \centering
    \begin{tabular}{lccc}
        \toprule
        \textbf{Model} & \makecell{\textbf{Zero-Shot Mean} \\ \textbf{Zero-Shot Std}} & \makecell{\textbf{Manual Mean} \\ \textbf{Manual Std}} & \makecell{\textbf{BM25 Mean} \\ \textbf{BM25 Std}} \\
        \midrule
        GPT-5-mini & \makecell{0.4149 $\pm$ 0.0151} & \makecell{\textbf{0.4170} $\pm$ 0.0106} & \makecell{0.4041 $\pm$ \textbf{0.0105}} \\
        DeepSeek-V4-Pro & \makecell{0.3934 $\pm$ 0.0215} & \makecell{\textbf{0.3958} $\pm$ 0.0207} & \makecell{0.3634 $\pm$ \textbf{0.0166}} \\
        LLaMA-3.3 & \makecell{\textbf{0.3864} $\pm$ 0.0175} & \makecell{0.3143 $\pm$ \textbf{0.0070}} & \makecell{0.3284 $\pm$ 0.0110} \\
        \bottomrule
    \end{tabular}
\end{table}

\begin{tcolorbox}[
  breakable,
  colback=gray!5!white,
  colframe=gray!75!black,
  title=Answer to RQ2,
  fonttitle=\bfseries,
  boxrule=0.8pt,
  arc=2pt
]
Neither exemplar selection method reliably improved on zero-shot prompting. Manually selected exemplars changed macro-F1 for GPT-5-mini and DeepSeek-V4-Pro by less than the run-to-run standard deviation and lowered it for LLaMA-3.3 by up to 0.0650. BM25-based selection scored below zero-shot prompting in five of the six model--context pairings and on par in the sixth.
\end{tcolorbox}

\subsection{RQ3: RAG Evaluation}\label{sec:results_rq3}
Table~\ref{tab:rq3-median-macro-f1} shows the median macro-F1 scores of the RAG-pipeline evaluations. Employing the RAG pipeline lowers performance for all models compared to their corresponding configurations in Table~\ref{tab:rq1-result-table} ($\mathcal{C}_\text{pr-all}$, CoT, BoW). For GPT-5-mini and LLaMA-3.3, the losses ($-0.0101$ and $-0.0045$) are smaller than the run-to-run standard deviations of both the RAG and the non-RAG configuration, whereas DeepSeek-V4-Pro's loss ($-0.0241$) exceeds them. Comparing the standard deviations in Table \ref{tab:rq3-mean-std-macro-f1} with those in Table~\ref{tab:rq1-mean-std-dev}, the RAG pipeline leaves the variability of GPT-5-mini and DeepSeek-V4-Pro roughly unchanged (0.0153 $\rightarrow$ 0.0173 and 0.0183 $\rightarrow$ 0.0199) and lowers that of LLaMA-3.3 (0.0262 $\rightarrow$ 0.0184). LLaMA-3.3 and DeepSeek-V4-Pro have the same mean in Table~\ref{tab:rq3-mean-std-macro-f1} by coincidence: their five scores differ, and the means differ only in the fifth decimal place (0.37810 and 0.37806). For the \textit{Incorrect} category, RAG left median F1 unchanged for GPT-5-mini (0.3704), lowered it for LLaMA-3.3 (from 0.1905 to 0.1000), and increased it for DeepSeek-V4-Pro (from 0.3333 to 0.4000).

\begin{table}[htbp]
    \caption{Median of macro-F1 scores for the RQ3 runs (using $\mathcal{C}_\text{pr-all}$ for CRC context level, CoT = True, BoW = True, $k=5$ retrieved chunks). Bold marks the highest median.}\label{tab:rq3-median-macro-f1}
    \centering
    \begin{tabular}{lc}
        \toprule
        \textbf{Model} & \textbf{Macro-F1} \\
        \midrule
        GPT-5-mini & \textbf{0.4414} \\
        LLaMA-3.3 & 0.3862 \\
        DeepSeek-V4-Pro & 0.3835 \\
        \bottomrule
    \end{tabular}
\end{table}

\begin{table}[htbp]
    \caption{Mean and standard deviation of RQ3 macro-F1 across runs. Bold marks the highest mean and the lowest standard deviation.}\label{tab:rq3-mean-std-macro-f1}
    \centering
    \begin{tabular}{lc}
        \toprule
        \textbf{Model} & \makecell{\textbf{Macro-F1} \\ \textbf{Mean \& Std}} \\
        \midrule
        GPT-5-mini & \makecell{\textbf{0.4436} $\pm$ \textbf{0.0173}} \\
        LLaMA-3.3 & \makecell{0.3781 $\pm$ 0.0184} \\
        DeepSeek-V4-Pro & \makecell{0.3781 $\pm$ 0.0199} \\
        \bottomrule
    \end{tabular}
\end{table}

\begin{tcolorbox}[
  breakable,
  colback=gray!5!white,
  colframe=gray!75!black,
  title=Answer to RQ3,
  fonttitle=\bfseries,
  boxrule=0.8pt,
  arc=2pt
]
Retrieving Nova documentation did not improve classification in the evaluated PR-all configuration with CoT and BoW. It lowered median macro-F1 for all three models, but only the drop for DeepSeek-V4-Pro ($-0.0241$) exceeded the run-to-run standard deviations.
\end{tcolorbox}

\subsection{RQ4: Practitioner Survey Results}\label{sec:results_rq4}

We received 43 responses to the practitioner survey between 30 September and 22 November 2026. When quoting free-text answers we refer to respondents as P1--P43 in order of submission.

\begin{figure}[t]
    \centering
    \includegraphics[width=\textwidth]{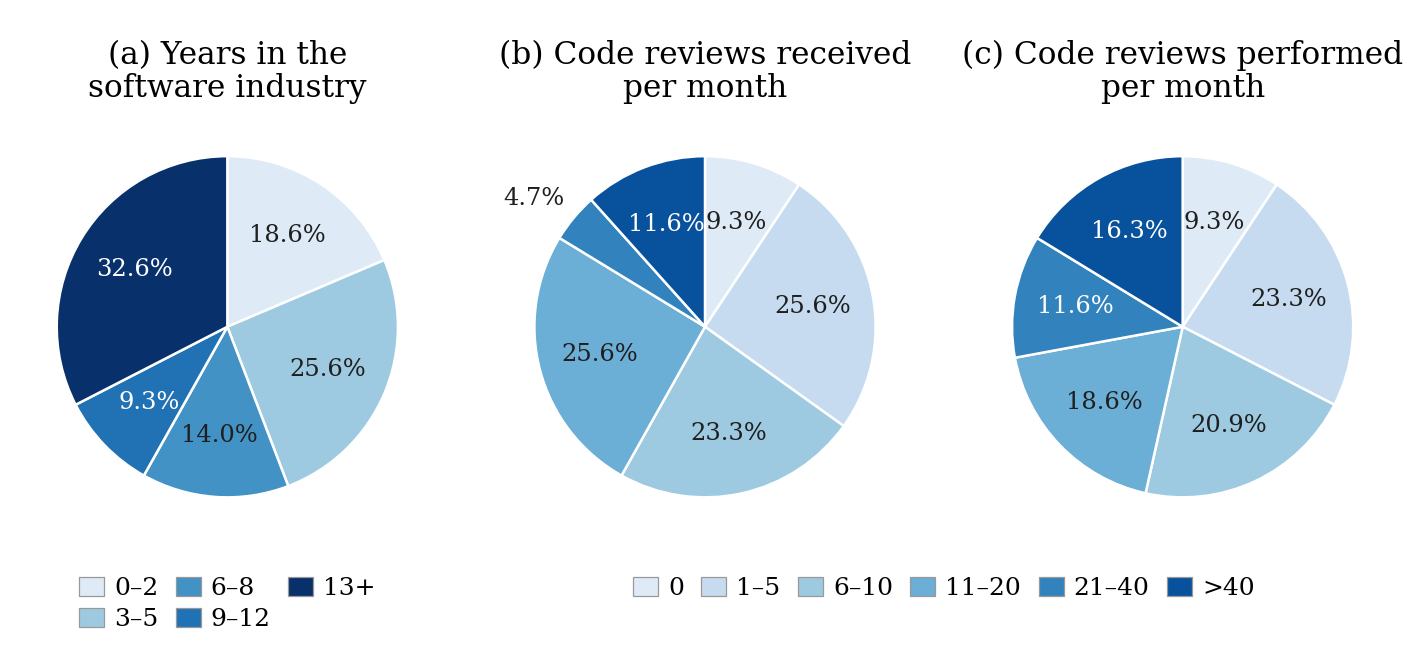}
    \caption{Survey respondents ($N = 43$): (a) years in the software industry, and the number of code reviews they (b) receive and (c) perform per month.}\label{fig:survey-demographics}
\end{figure}

\begin{figure}[t]
\centering
\includegraphics[width=\textwidth]{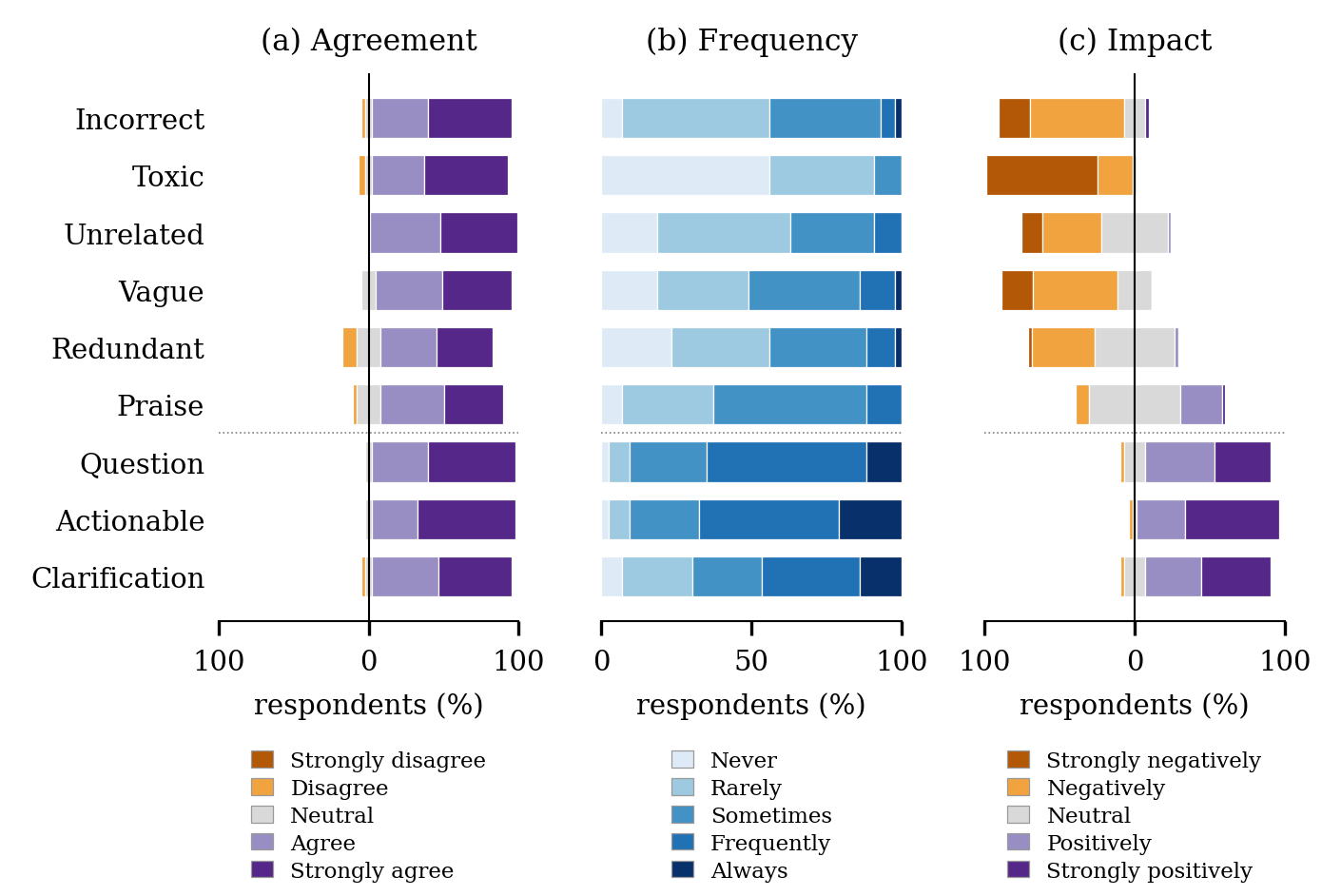}
\caption{Ratings of human-written comments: (a) agreement with each category's definition, (b) how often respondents encounter such comments, and (c) their impact on the code review process. The dotted line separates the six smells from the three useful categories.}\label{fig:survey-human}
\end{figure}

\begin{figure}[t]
\centering
\includegraphics[width=0.8\textwidth]{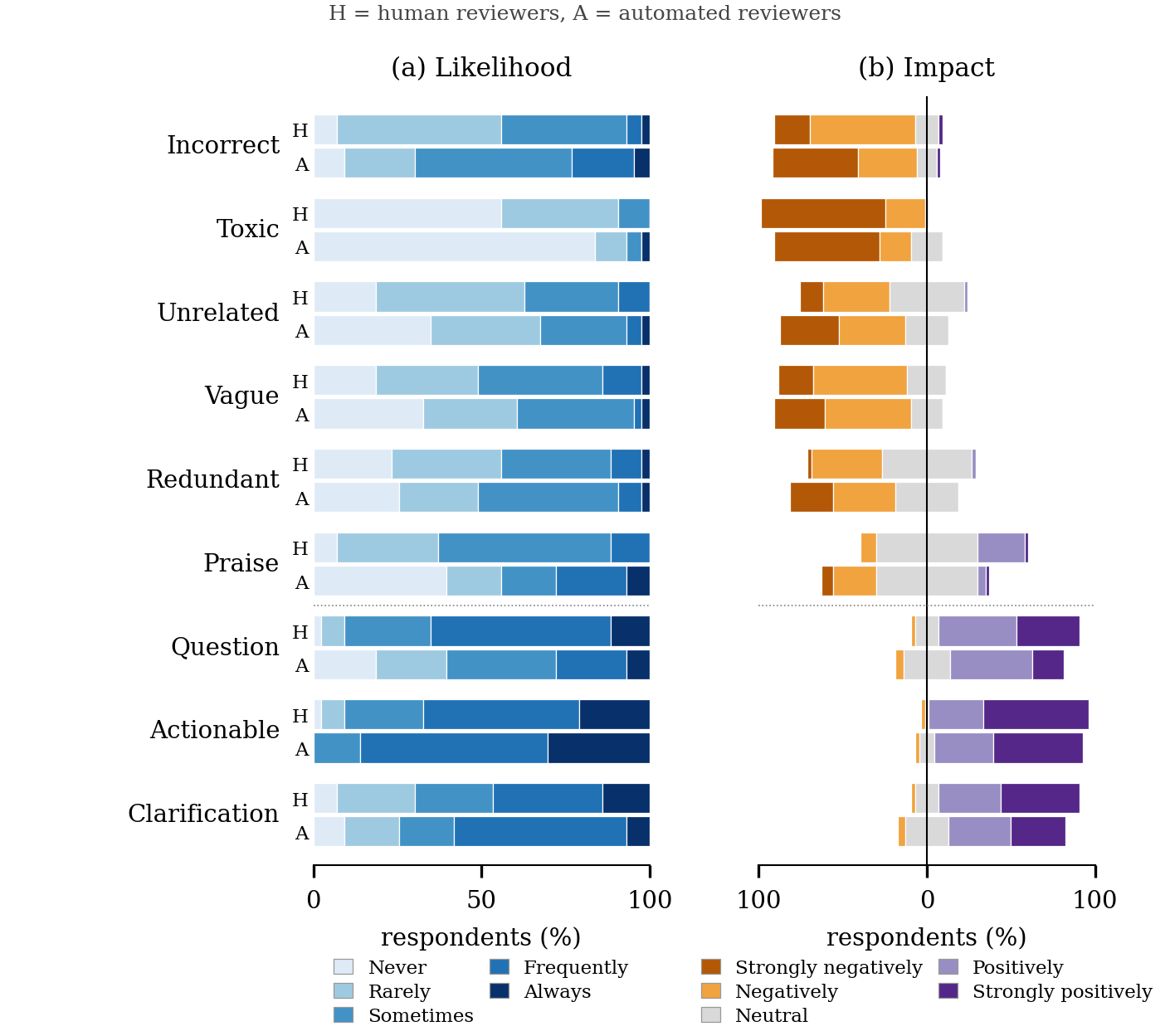}
\caption{Ratings of each category for human (H) and automated (A) reviewers ($N = 43$): (a) how often respondents encounter the category from human reviewers (H) and how likely they think an automated reviewer is to generate it (A), and (b) the impact of such comments on the code review process.}\label{fig:survey-bot}
\end{figure}

\begin{figure}[t]
\centering
\includegraphics[width=\textwidth]{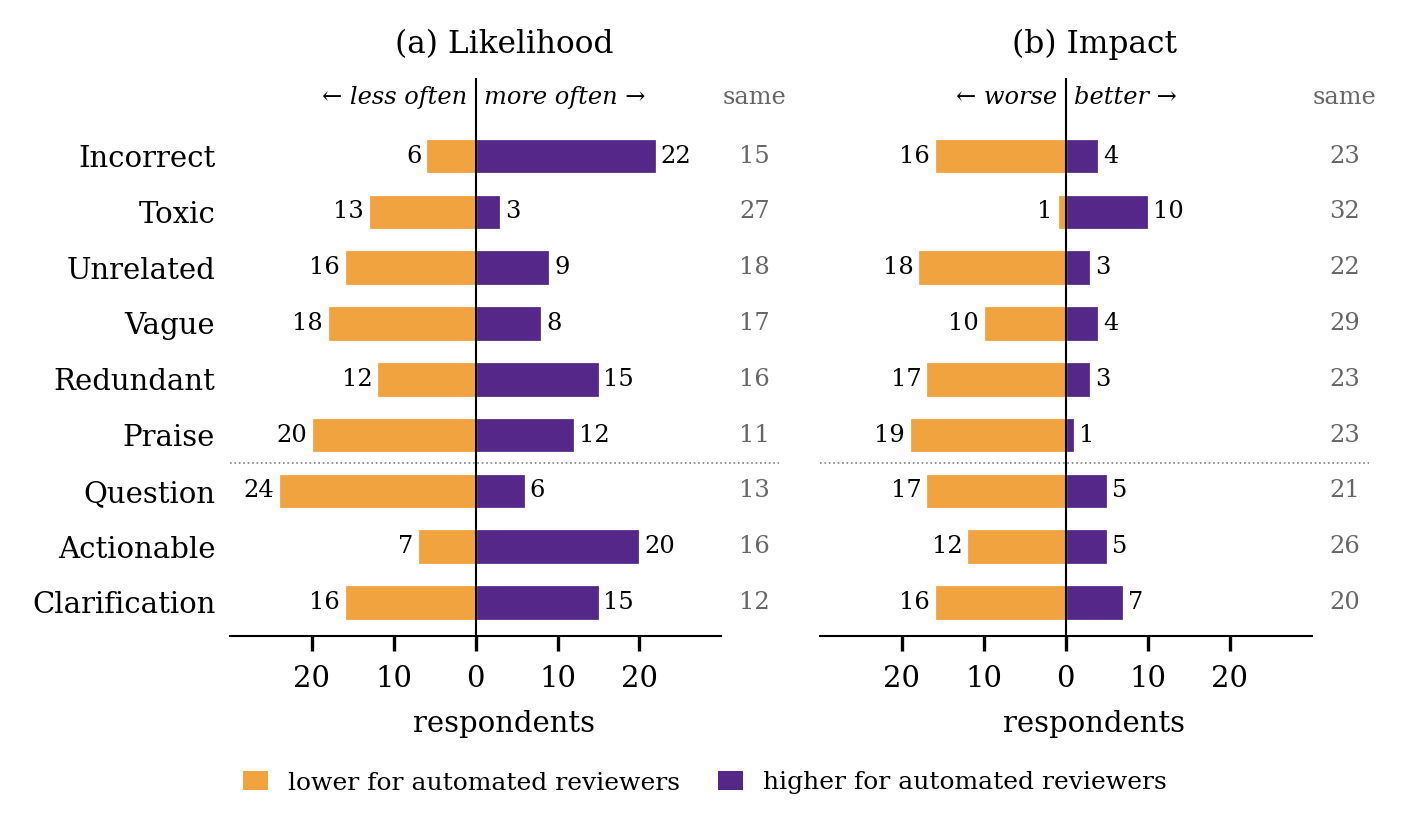}
\caption{Number of respondents who rated each category lower, higher, or the same for automated reviewers as for human reviewers ($N = 43$): (a) likelihood for automated reviewers against frequency for human reviewers, and (b) impact, where a lower rating means a worse impact.}\label{fig:survey-paired}
\end{figure}

\paragraph{Respondents.} Of the 43 respondents, 32 (74.4\%) reported engineering or development roles. The other respondents included four managers or team leaders, three students (two computer science students and a graduate student researcher), two consultants, a software certification specialist, and a business analyst. The replication package shows how we grouped the 30 distinct titles. Experience is spread across all ranges (Figure~\ref{fig:survey-demographics}a), and 38 respondents (88.4\%), including both computer science students, receive and perform code reviews every month (Figure~\ref{fig:survey-demographics}b--c). Of the other five, one receives reviews but performs none, one performs reviews but receives none, and three reported no review activity. Excluding these three changed the percentages for the closed-ended items, including the ratings in Figures~\ref{fig:survey-human} and~\ref{fig:survey-bot}, by at most 4.7 percentage points after rounding and did not reverse any comparison in Figure~\ref{fig:survey-paired}.

\paragraph{Themes in the open-ended responses.} We received 82 nonblank answers to the four open-ended questions. We assigned at least one theme to 64 of them, from 35 respondents, and identified 19 themes (Table~\ref{tab:survey-themes}). The other 18 answers had no codable content: one answer to Q15 referred back to Q11 without adding a reason, and seventeen answers to Q19 indicated no additional use for a tool or contained only a dash or ``N/A''.

\begin{table}[t]
\centering
\caption{Themes from the practitioner survey. The count $n$ gives the number of distinct respondents per theme. A respondent can appear in several rows.}
\label{tab:survey-themes}
\small
\setlength{\tabcolsep}{5pt}
\begin{tabularx}{\linewidth}{@{}l r >{\raggedright\arraybackslash}X@{}}
\toprule
\textbf{Theme} & \textbf{n} & \textbf{Example from a response (paraphrased)} \\
\midrule
\multicolumn{3}{@{}l}{\textbf{Q11. Human review comments}} \\
Changes to the taxonomy & 5 & P16 proposed merging \textit{Question} and \textit{Clarification}. \\
Context and category boundaries & 4 & P18 anticipated difficulty choosing among the categories. \\
Writing and discussing feedback & 4 & P41 described having little time to write thoughtful feedback. \\
Fit with everyday reviews & 3 & P6 questioned the purpose of classifying review comments. \\
\midrule
\multicolumn{3}{@{}l}{\textbf{Q15. Bot and agent comments}} \\
Classifying agent feedback & 12 & P8 would drop \textit{Unrelated}, \textit{Toxic}, and \textit{Vague} for agents. \\
Accuracy and usefulness & 7 & P41 found some agent comments correct but unimportant. \\
Agent design and configuration & 6 & P11 linked the quality of agent feedback to model choice. \\
Agents in the review workflow & 4 & P6 questioned the value of having one agent flag another's errors. \\
\midrule
\multicolumn{3}{@{}l}{\textbf{Q17. Company practices}} \\
Review norms and training & 6 & P13's company teaches new developers how to review code. \\
Improving review agents & 6 & P33's team uses replies to improve the review agent. \\
Evaluating review findings & 4 & P20's team checks whether several review runs agree. \\
Automated review workflows & 3 & P27's team lets a bot review each merge request first. \\
Limits on intervention & 2 & P18 reported that the company took no preventive action. \\
\midrule
\multicolumn{3}{@{}l}{\textbf{Q19. Additional uses for tools}} \\
Review analytics and impact & 13 & P19 proposed relating comment categories to time to merge. \\
Agent support and automation & 9 & P26 proposed checking their own code locally before a commit. \\
Reviewer learning and reflection & 5 & P17 suggested guiding newcomers through their first review. \\
Comment quality and labeling & 5 & P31 wanted a tool to filter out negative comments. \\
Conditions for adoption & 3 & P41 questioned the value of the taxonomy for review analysis. \\
Other tasks and review stages & 2 & P32 suggested applying the taxonomy to design and test case reviews. \\
\bottomrule
\end{tabularx}
\end{table}

\paragraph{Acceptability of the taxonomy.} For seven of the nine categories, at least 90\% of respondents agree or strongly agree with the definition (Figure~\ref{fig:survey-human}a), and no category receives a ``Strongly Disagree'' answer. Agreement is lower for \textit{Redundant} (74.4\%) and \textit{Praise} (81.4\%), where most of the remaining respondents are neutral rather than in disagreement. Overall, 37 respondents (86.0\%) consider the taxonomy a good way to categorize code review comments.

Five of the ten respondents who answered Q11 proposed changes to the taxonomy. P19 and P31 suggested adding \textit{Nitpick}. P31 described it as the most common kind of comment they encountered. P19, who had used \emph{Conventional Comments}~\citep{slaughter_conventional_comments} at two companies, suggested adding it as either a separate category or a subcategory to another category. Conventional Comments, a labeling convention for review comments, uses the label \texttt{nitpick} for a minor request based on personal preference that should not delay approval~\citep{slaughter_conventional_comments}.

Three of the four respondents who discussed category boundaries in Q11 had endorsed the taxonomy overall. P23, for example, disagreed with the definition of \textit{Redundant} and wrote that ``the boundary between Clarification and Redundant is not clear.'' P23 stated that they sometimes summarize a block of code to check whether the author shares their understanding of it. Such a summary restates the code, as a \textit{Redundant} comment does, but it serves to check understanding. Another respondent who endorsed the taxonomy, P30, wrote that \textit{Incorrect} ``cannot be differentiated from useful when context is not given''. Section~\ref{sec:results_rq1} examines one source of that context by comparing classification with and without replies.

\paragraph{Frequency and impact.} Both ratings clearly separate the smells from the useful categories (Figure~\ref{fig:survey-human}b--c). Respondents encounter \textit{Actionable} and \textit{Question} comments most often (67.4\% and 65.1\% answer Frequently or Always) and rate all three useful categories positively (83.7\% to 95.3\%), whereas at most 14.0\% encounter any single smell frequently. Among the smells, \textit{Toxic} is rated most harmful (42/43 negative) but is the rarest: 55.8\% of respondents have never encountered it. P16 and P31 mentioned the rarity of toxic comments when discussing how the taxonomy fits everyday reviews (Q11). Both chose \emph{Never} for frequency and \emph{Strongly Negatively} for impact.

Among the smells that most respondents rate negatively, \textit{Vague} (76.7\% negative) and \textit{Incorrect} (83.7\% negative) are the ones they meet most often (51.2\% and 44.2\% at least sometimes). Sixteen respondents both encountered \textit{Incorrect} comments at least sometimes and rated their impact negatively. Fourteen gave this combination of answers for \textit{Vague}. These were the highest counts among the six smells. \textit{Praise} is the most frequently encountered smell (62.8\% at least sometimes), but 60.5\% rate its impact as neutral and only 9.3\% as negative.

\paragraph{Comments from automated reviewers.} Figure~\ref{fig:survey-bot} compares the ratings of comments written by automated reviewers, such as review bots and AI agents, with those of human-written comments. For each category, the upper bar (H) repeats the human distribution from Figure~\ref{fig:survey-human} and the lower bar (A) shows the distribution for automated reviewers. Figure~\ref{fig:survey-paired} compares each respondent's two ratings directly. In all nine categories, the largest group of respondents gave human and automated comments the same impact rating. The clearest expectation is that automated reviewers ask fewer questions (24 respondents rate them lower, 6 higher). \textit{Incorrect} is the smell most expected from automated reviewers: 69.8\% expect it at least sometimes, compared with 44.2\% who encounter it that often from human reviewers. When rating the impact of \textit{Incorrect} comments, 22 of the 43 respondents chose the strongest negative rating for automated reviewers and nine chose it for human reviewers. Comments from automated reviewers are also judged more harshly: in eight of the nine categories, more respondents rate a comment's impact as worse when it comes from an automated reviewer than when it comes from a human. The shift is largest for \textit{Praise} (19 worse, 1 better), which 32.6\% of respondents rate negatively when it comes from an automated reviewer. Of the 39 respondents who rated human-written praise as neutral or positive, ten rated praise from an automated reviewer negatively. \textit{Toxic} is the only exception in direction (10 better, 1 worse).

Thirty-one respondents (72.1\%) endorsed the taxonomy for automated comments. Seven endorsed it only for human comments and one only for automated comments. Of the 14 coded answers to Q15, 12 addressed which categories fit agent feedback. P3 proposed a category for hallucinations. P28 suggested adding \textit{Verbose} because agent comments ``can almost always be simplified'' and dropping \textit{Toxic} because agents rarely produce such comments. In the full sample, 36 of 43 respondents chose \emph{Never} for the likelihood of a \textit{Toxic} comment from an agent (Figure~\ref{fig:survey-bot}a).

P38 is one of the respondents who rated \textit{Incorrect} comments worse when they come from an automated reviewer: neutral for a human reviewer and strongly negative for an agent. In Q15, P38 explained that a mistake by a colleague could reveal a disagreement about the design and start a discussion. They also explained that a similar mistake by an agent prompted them to check whether the agent knew the project's constraints, such as its commitments to backward compatibility.

Six respondents discussed how agent design and configuration shape feedback. P25 endorsed the taxonomy for agents in Q14, yet suggested in Q15 that a separate taxonomy might fit them better. P25 also suggested that teams could prevent many smells through review guidelines or prompts.

\paragraph{Current practices and interest in tooling.} Thirteen respondents (30.2\%) reported that their company took steps to prevent low-quality comments (Q16). All 13 answered Q17, as did two respondents who had selected ``No''. One of these two respondents, P41, reported tuning bots despite seeing little scope to intervene in peer reviews.

Out of the 15 respondents who answered Q17, six described review norms or training and six described efforts to improve review agents. P14's team, for example, used an agent that posted findings above a confidence threshold on each PR, where developers could inspect the remaining findings through a link and give feedback through replies or ratings.

Q18 required respondents to select at least one of two tools. Of the 43 respondents, 21 chose both, 15 chose only real-time feedback, and seven chose only retrospective analysis. In total, 36 (83.7\%) selected real-time feedback and 28 (65.1\%) selected retrospective analysis. Real-time feedback also comes with a speed requirement: P20, who selected only this tool, explained in Q19 that it would have to be ``almost instant'' to be worth using.

The most common theme in Q19 was review analytics and impact (13 of 25 respondents with coded answers). P36 proposed tracking how often questions, suggestions, and clarifications lead to code changes. P16 reported that their company already uses subsequent code changes to identify influential comments (Q17). Nine respondents discussed agent support and automation. For example, P5 proposed routing questions to a person and letting an agent make routine fixes with the author's approval.

\begin{tcolorbox}[
  breakable,
  colback=gray!5!white,
  colframe=gray!75!black,
  title=Answer to RQ4,
  fonttitle=\bfseries,
  boxrule=0.8pt,
  arc=2pt
]
Thirty respondents endorsed the taxonomy for both human and automated comments. The open-ended answers help explain the limits of that endorsement. For human comments, the same text could fit two labels depending on its purpose, as with P23's summaries that check understanding. For agents, respondents questioned whether some categories applied at all. They further identified low-quality comment attributes specific to agents that are omitted in our taxonomy, such as excessive detail.
\end{tcolorbox}

\section{Discussion}
\label{sec:discussion}
This section discusses the implications of our findings. We interpret the results and outline directions for future work.

\subsection{Implications for Researchers}\subsubsection{Automated Annotation}
A tool that checks a draft comment cannot use replies that have yet to be written. Of the contexts we evaluated, only $\mathcal{C}_\text{diff}$ is available for every draft. Our labels reflect the full discussion (Section~\ref{sec:manual_labelling}), so the $\mathcal{C}_\text{diff}$ results estimate what such a tool can achieve (Section~\ref{sec:internal_validity}). When annotating published comments, researchers can also use the reply thread and other discussions on the PR, but whether they should depends on the research question. If a study examines the discussion that a comment causes, a classifier that sees the replies lets the exchange under study influence the label. P33, for example, proposed identifying vague or redundant comments that lead to ``unnecessary back-and-forth'' (Q19, Table~\ref{tab:survey-themes}). Researchers could classify the initial comment with $\mathcal{C}_\text{diff}$ and reserve the replies for assessing the ensuing discussion.

\subsubsection{Use of Heuristics}
The results in RQ1 show that PR-level context lowers performance when given unconditionally. Gating it with the bag-of-words heuristic, which keeps it for only 15 of the 448 comments, reduces this loss, but does not consistently outperform $\mathcal{C}_\text{thread}$ (Section~\ref{sec:results_rq1}). For the 15 comments that receive it, the PR-level context does help, but they are too few to change overall macro-F1 measurably. These results caution against indiscriminate use of PR context, but leave open which comments benefit from it. Measuring the benefit of gating would need a dataset with more such comments and a keyword list fixed before inspecting the data. Similar heuristics could decide when to give an LLM additional context, for example based on whether the comment's author recently made other comments. Static analysis could link the commented code to other changed code that calls it or that it calls, and provide the threads on that code. Since retrieved documentation did not improve classification in RQ3, a similar gate could show it only when the comment refers to a project convention or guideline.

\subsubsection{Performance Stability Across Runs}
Table~\ref{tab:stability} summarizes the run-to-run variability of the 12 RQ1 configurations (Table~\ref{tab:rq1-mean-std-dev}). GPT-5-mini is the least stable model on average, which is consistent with it being the only model whose temperature could not be set to 0.0. The largest maximum belongs to LLaMA-3.3 (0.0262, at $\mathcal{C}_\text{pr-all}$ with chain-of-thought) and the smallest to DeepSeek-V4-Pro (0.0217, at $\mathcal{C}_\text{thread}$ with chain-of-thought). The share of predictions that change between two runs supports the temperature explanation only without chain-of-thought, where GPT-5-mini changes 12.0\% of its predictions against 4.4\% and 8.8\% for the other two. With chain-of-thought, LLaMA-3.3 and DeepSeek-V4-Pro change more predictions than GPT-5-mini, and their standard deviations rise; for LLaMA-3.3 this is visible even at $\mathcal{C}_\text{diff}$ (0.0042 vs.\ 0.0113). Once chain-of-thought is held fixed, no consistent relationship between context level and variability is apparent, so for these two models variability depends more on chain-of-thought output than on context level. Researchers designing automated annotation pipelines should account for variability, particularly when using GPT-5-mini or chain-of-thought output with LLaMA-3.3 and DeepSeek-V4-Pro, and should prefer configurations that balance performance with low variance.

\begin{table}[htbp]
\caption{Run-to-run variability in RQ1. Each configuration's standard deviation of macro-F1 is taken over its five runs and then summarized across the twelve configurations. Changed predictions are the share of comments whose predicted label differs between two runs of the same configuration, averaged over all pairs of runs.}\label{tab:stability}
\small
\centering
\begin{tabular}{lccc}
\toprule
 & \textbf{GPT-5-mini} & \textbf{LLaMA-3.3} & \textbf{DeepSeek-V4-Pro} \\
\midrule
Mean std.\ dev. & 0.0157 & 0.0109 & 0.0120 \\
Median std.\ dev. & 0.0163 & 0.0063 & 0.0112 \\
Maximum std.\ dev. & 0.0230 & 0.0262 & 0.0217 \\
Mean std.\ dev., without / with CoT & 0.0155 / 0.0159 & 0.0052 / 0.0165 & 0.0088 / 0.0153 \\
Changed predictions, without / with CoT & 12.0\% / 12.5\% & 4.4\% / 14.4\% & 8.8\% / 18.0\% \\
\bottomrule
\end{tabular}
\end{table}

\subsubsection{Praise as a Smell}
The survey does not show that practitioners consider human-written \textit{Praise} harmful. Of the 43 respondents, 26 (60.5\%) rated its impact as neutral, 13 (30.2\%) as positive and four (9.3\%) as negative (Section~\ref{sec:results_rq4}). We count \textit{Praise} as a smell because it gives the author nothing to act on in the current change, not because it harms the review. The label therefore marks comments that a tool can pass over, rather than comments it should discourage (Section~\ref{sec:flagging}). Studies that define smells by their harm could group \textit{Praise} with the useful categories instead. \textit{Praise} is also the largest smell category in our dataset (70 of 159 smells), so this choice affects any smell-versus-useful score. For automated reviewers the survey points the other way: 32.6\% of respondents rated praise from an automated reviewer negatively.

\subsubsection{Nitpicking and Review Priority}
One way to implement P19's suggestion to add \textit{Nitpick} (Section~\ref{sec:results_rq4}) is to make it a subcategory of \textit{Actionable}. A reviewer may ask for a minor formatting change and explain why they prefer it. This comment can be both a nitpick and an \textit{Actionable} request under our definition. As a top-level category, \textit{Nitpick} would give annotators two possible labels for this comment in our single-label taxonomy. Placing it under \textit{Actionable} would preserve both descriptions.

Our labels do not record whether the requested change must be made before approval. P39 distinguished bugs that block approval from fixes that can wait for a later review (Q11). P11 reported a company rule against delaying approval over minor formatting (Q17). For teams using \emph{Conventional Comments}~\citep{slaughter_conventional_comments}, a dataset could record the reviewer's \texttt{blocking} or \texttt{non-blocking} marker alongside our label. P5 proposed checking that the text matches the reviewer's label, citing a comment marked \texttt{nitpick} that actually reports a correctness bug (Q19).

\subsection{Implications for Practitioners}
\subsubsection{Inclusion of More PR-Context}
Including all of the author's other comment threads ($\mathcal{C}_\text{pr-all}$) gives no advantage over the top five ($\mathcal{C}_\text{pr-5}$): the differences between the two reflect run-to-run variation (Section~\ref{sec:results_rq1}), and neither improves on $\mathcal{C}_\text{thread}$ when given unconditionally. When PR-level context is used, the top-5 BM25-ranked selection is the more economical choice, as it needs about 17\% less per-comment input text than $\mathcal{C}_\text{pr-all}$ without the bag-of-words trigger. The larger saving comes from the bag-of-words trigger itself, which provides PR-level context for only 15 of the 448 comments while scoring close to $\mathcal{C}_\text{thread}$ (higher in seven of twelve pairings).

\subsubsection{Choosing Exemplars for Codebases}
Exemplars gave little benefit in this task. Manually selected exemplars improved on zero-shot prompting by at most $0.0115$, within run-to-run variation, whereas they cost LLaMA-3.3 up to $0.0650$, and BM25-retrieved exemplars generally scored below zero-shot prompting. Zero-shot prompting is therefore the safer default. If a project does use exemplars, expert-selected ones scored higher than BM25-retrieved ones in five of the six model--context pairings, which suggests that BM25 lexical similarity is a poor proxy for selecting useful exemplars in this task.

\subsubsection{Contextual Mismatch in RAG}
Our findings indicate that injecting technical project documentation via RAG does not improve performance: it lowers the median macro-F1 of all three models, clearly so for DeepSeek-V4-Pro. One explanation is that most of the retrieved documentation describes the project's technical design, whereas CRC smells concern how review comments communicate.

\subsubsection{Chain-of-thought for Explainability}
A generated rationale could explain why a tool flagged a comment, provided that generating it does not lower accuracy. In the two settings most relevant to draft and retrospective feedback, $\mathcal{C}_\text{diff}$ and $\mathcal{C}_\text{thread}$, chain-of-thought prompting raised median macro-F1 for LLaMA-3.3 and DeepSeek-V4-Pro. For GPT-5-mini, the median was unchanged at $\mathcal{C}_\text{diff}$ and fell by $0.0130$ at $\mathcal{C}_\text{thread}$ (Table~\ref{tab:rq1-result-table}). Q18 asked only about interest in the two tools, not about explanations, so whether reviewers would find the explanations useful remains an open question.

\subsubsection{Choosing Which Comments to Flag}\label{sec:flagging}
\surveyedit{For \textit{Incorrect} comments, a tool could show the relevant code and leave the decision to the reviewer and author. P5, who selected both tools in Q18, proposed an immediate check when a comment ``makes a claim that does not hold up against the code'' (Q19). However, a mistaken claim is not always a problem to fix: P6, who selected only retrospective analysis, described how colleagues can discuss a mistaken claim and agree to set it aside (Q11). The classifier also raises false alarms. In the diff-only run (Figure~\ref{fig:rq1-diff-confusion-matrix}), one of the two comments GPT-5-mini labeled \textit{Incorrect} was a \textit{Clarification}. Even with later discussion available (Figure~\ref{fig:rq1-pr-all-confusion-matrix}), the eight comments it labeled \textit{Incorrect} included a \textit{Question} and a \textit{Clarification}.}

P5 also suggested flagging vague comments such as ``this feels off'' (Q19). P11 reported that their company's guidelines prohibit comments such as ``This makes no sense'' when the reviewer offers no next step (Q17). A tool could ask the reviewer to identify the affected code and explain the concern. However, using the \textit{Vague} label alone to trigger this prompt could lead to many false alarms depending on the used model's classification performance. For example, in the diff-only run, GPT-5-mini labeled 32 \textit{Actionable} comments as \textit{Vague} and correctly identified only two of the 13 \textit{Vague} comments (Figure~\ref{fig:rq1-diff-confusion-matrix}).

For \textit{Praise}, the decision to intervene depends on who wrote the comment and the project's review culture. Most respondents rated the impact of human-written \textit{Praise} as neutral, but 19 rated praise from an automated reviewer worse and only one rated it better (Section~\ref{sec:results_rq4}, Figure~\ref{fig:survey-paired}b). A team could therefore let human reviewers post praise without a warning and decide per project whether its agents should post it.

\subsubsection{Using Review Histories for Feedback}
A retrospective tool could show each reviewer how their comments are distributed across categories, as P16 proposed (Q19, Table~\ref{tab:survey-themes}). However, P42, who selected only real-time feedback, warned that analyzing reviewer behavior ``may disrupt the culture'' of a team. P14's suggestion to use the tool's feedback for self-assessment points to a way to address this concern. A private view could let reviewers inspect the comments behind their own counts and check the labels before drawing conclusions about their reviewing habits.

\section{Threats to Validity}\label{sec:threats}
This section details the threats to internal, external, and construct validity.

\subsection{Internal Validity}\label{sec:internal_validity}

Annotators infer the reviewer's intent from the available evidence. Even after the reconciliation described in Section~\ref{sec:manual_labelling}, the agreed label may differ from what the reviewer intended. Open coding also involves judgment. Other researchers might group the same ideas into different themes.

Each label reflects the full review discussion (Section~\ref{sec:manual_labelling}), which the $\mathcal{C}_\text{diff}$ classifier does not see. This is intended: the label records what the comment is, and a tool that classifies a newly posted comment must predict it before replies exist (Section~\ref{sec:methodology_rq1}). The $\mathcal{C}_\text{diff}$ results therefore estimate performance on new comments, and the gain from $\mathcal{C}_\text{thread}$ shows how much the replies add. For comments whose label depends mainly on the replies, which is likely for many \textit{Incorrect} comments, the comment and its diff hunk may not contain enough evidence to recover the label.

During classification, we set the temperature setting to 0.0 for the models that expose the parameter (LLaMA-3.3 and DeepSeek-V4-Pro) to increase the stability of the performance results. In the case of GPT-5-mini, however, the API did not provide an option to tune the temperature setting. To minimize the effects of the stochastic nature of this model, all experiments were done five times with these runs being taken into account while reporting performances.

Another threat arises from the possibility that our prompts were not optimal for any of the three models, which could affect output quality, consistency, and intent alignment, and therefore influence measured performance and cross-model comparisons.
While we use the same structured, schema-constrained template across settings to improve comparability, different prompt wordings, or context packaging might yield different outcomes. In particular, standard prediction does not rule out internal reasoning. The effect of explicitly requesting a rationale may therefore differ across models.

A further internal validity threat concerns the statistical interpretation of observed performance differences. Macro-F1 comparisons across configurations are based on a small number of runs over a dataset of 448 instances. No statistical significance tests were performed to determine whether differences in macro-F1 are meaningful rather than due to chance or class-imbalance effects. Readers should therefore treat comparisons between closely scoring configurations with caution.

\subsection{External Validity}
Our findings may not generalize beyond the specific models and data sources used in this study.
We evaluate detection using three LLMs (\emph{GPT-5-mini}, \emph{LLaMA-3.3-70B-Instruct}, and \emph{DeepSeek-V4-Pro}).
Because LLMs differ in pretraining corpora, instruction tuning, and alignment strategies, the observed effectiveness of these models may not transfer to other model families or future model versions.

All 448 comments come from one project, OpenStack Nova. Review practices may differ across projects. For instance, P8 described unwritten rules in several repositories, while P11 reported explicit company guidelines on what reviewers may request (Q17, Table~\ref{tab:survey-themes}). A classifier evaluated on Nova may encounter different ways of expressing the same request elsewhere.

The small sample may further limit generalization. We also selected smell candidates using the labels of \citet{turzo_dataset}, so errors in those labels could change which comments entered our dataset. Additionally, because the prior dataset used in the construction of our dataset is publicly available, some models may have seen parts of it during training. If exposure differs across models, cross-model comparisons may be less fair, and performance may appear higher than it would on truly unseen data. Since the dataset consists of code written in Python, the results in this study may differ from code review done on projects written in other programming languages.

Half of our dataset was selected as smell candidates, so smells are far more common in it than in a project's full stream of review comments. On a natural distribution, where smells are rarer, a classifier with the same recall would raise a larger share of false alarms than our confusion matrices suggest.

Our 43 survey respondents, recruited through the authors' networks and a public link, may not be representative of software practitioners in general.

\subsection{Construct Validity}
We assign a single primary label to each comment. As P23's example illustrates (Section~\ref{sec:results_rq4}), two interpretations can be plausible. In Figure~\ref{fig:rq1-pr-all-confusion-matrix}, GPT-5-mini predicted \textit{Clarification} for six of the 39 comments labeled \textit{Redundant}. Our evaluation counts all six as errors. The confusion matrix alone cannot establish whether any of these cases were ambiguous.

Q11 and Q15 explicitly invited respondents who answered ``No'' to elaborate. Those with reservations may therefore have been more likely to comment. The counts in Table~\ref{tab:survey-themes} measure how many respondents mentioned each theme. They cannot establish how many of the 43 respondents shared each view.

We chose the phrases for the bag-of-words trigger in RQ1 after manually inspecting the dataset, so the trigger may fit these comments better than it would fit comments from other projects. A different set of phrases would change which comments receive PR-level context and could produce different results.
Also, the PR-level context includes only the comment threads that the same author started on the same revision. Including threads from other authors or from other revisions of the PR could have produced different results. Similarly, we picked the number of additional comment threads given in the $\mathcal{C}_\text{pr-5}$ as 5. A different number of comment threads could have produced different results.

In RQ3, we retrieve two releases of the OpenStack Nova specifications and developer documentation as our knowledge source. However, a threat to construct validity arises from the fact that we retrieve the latest versions of these sources in those specific releases. This could result in the RAG retrieving knowledge unavailable to the developers at the time of their commenting on the code reviews.

In RQ2, exemplars are given at the $\mathcal{C}_\text{diff}$ level, while the comment under evaluation is given at $\mathcal{C}_\text{pr-5}$ or $\mathcal{C}_\text{thread}$. This mismatch in format may explain part of the drop with exemplars, especially for LLaMA-3.3. We also tested only lexical retrieval (BM25) for exemplars, although the RAG pipeline uses dense BGE-M3 embeddings; a dense-retrieval condition would test our explanation that lexical similarity is a poor proxy for useful exemplars.

Additionally, during the creation of the RAG knowledge base, we chunk the texts on a section-level. This may not be the optimal chunking granularity and different levels of chunking may produce better model performance.

The survey's formulation may have biased the answers. Respondents saw the categories labeled as smells or useful before rating their impact, and were asked to agree with our definitions rather than choose between alternatives. Q18 offered no option to decline both tools. The selections therefore give limited evidence about willingness to adopt either tool in practice. The ratings of comments from automated reviewers in Part~3 are expectations: respondents rated each category in general, not comments that an automated reviewer had actually written.

\section{Conclusion}\label{sec:conclusion}
This paper investigates how contextual scope, exemplar selection, and retrieval-augmented generation affect the classification of code review comment smells by large language models. We evaluated three models on 448 labeled comments from the OpenStack Nova project and measured performance with macro-F1. We also surveyed 43 practitioners about how well the underlying taxonomy fits comments from human and automated reviewers.

The reply thread provided the most useful additional context. Including other PR threads unconditionally reduced performance, while selectively including them helped comments that referred to other discussions. However, this strategy did not consistently outperform the reply thread alone. Neither manual nor BM25-based exemplar selection reliably improved classification over zero-shot prompting. Similarly, retrieving project documentation did not improve macro-F1 in the evaluated configuration.

RQ4 suggests that a review tool should distinguish the category of a comment from the need to intervene. An actionable request may be optional, and a comment that requests no change can still help a review. Together, RQ1 and RQ4 make improving detection of \textit{Incorrect} and \textit{Vague} comments a priority: among the smells most respondents rate negatively, these are the ones they meet most often, yet the best RQ1 configuration labeled most of them as useful. This matters most for feedback on drafts, where the classifier has no replies to draw on.

Across all classification research questions, GPT-5-mini consistently outperforms the other models, achieving the highest median macro-F1 in every configuration. The overall performance range is approximately 0.30--0.48 in macro-F1. We did not compare against a non-LLM baseline or express the agreement between the two annotators in macro-F1, so these scores do not show how much of the remaining error comes from the difficulty of the task and how much from the models.

Several directions remain open for future work. Constructing larger annotated datasets through semi-automated pipelines, using context-augmented configurations evaluated here, would improve statistical power and generalization.
Investigating dense embedding-based retrieval as a replacement for BM25, both for exemplar selection and for ranking which PR-level comment threads to include, would clarify whether the weakness observed in RQ2 is specific to exemplar selection or extends to context selection more broadly. Evaluating retrieval strategies against more targeted knowledge bases could improve performance for the RAG pipeline. Real-time feedback must also be fast: P20 asked for ``almost instant'' feedback. Measuring the latency and cost of each configuration, which rise with chain-of-thought output and retrieval, would show which configurations suit such a tool. Finally, a user study examining whether automated smell detection and chain-of-thought rationales lead to measurable improvements in review comment quality would provide the external validation necessary to deploy such systems in practice. The two tools in our survey, real-time feedback to the reviewer and retrospective analysis of a project's review history, are candidates for such a study.

\begin{acks}

This work was supported by the Scientific and Technological Research Council of Türkiye (TÜBİTAK) under Grant No. 126E749.

\end{acks}

\bibliographystyle{ACM-Reference-Format}
\bibliography{references}

\appendix
\section{Survey Questions}\label{app:survey}

Table~\ref{tab:survey-questions} gives the wording of the survey questions as respondents saw them, with their answer options. The three matrix questions of Part~2 and the two of Part~3 were asked once for each of the nine categories.

\begin{table}[h]
\centering
\caption{Survey questions and answer options.}\label{tab:survey-questions}
\small
\begin{tabularx}{\linewidth}{@{}l >{\raggedright\arraybackslash}X >{\raggedright\arraybackslash}X@{}}
\toprule
\textbf{No.} & \textbf{Question} & \textbf{Answer options} \\
\midrule
\multicolumn{3}{@{}l}{\textbf{Part 1. Consent and demographics}} \\
Q1 & Email address (recorded by Google Forms; used only for the raffle and to share the findings, and not part of the released data) & Email \\
Q2 & Do you consent to the inclusion of your responses in the published survey results? (followed by a note on anonymity) & Yes (required to take part) \\
Q3 & What is your current job title? & Open-ended \\
Q4 & For how many years have you been working in the software industry? & 0--2, 3--5, 6--8, 9--12, 13+ \\
Q5 & How many times do you get code review on your code in a month? & 0, 1--5, 6--10, 11--20, 21--40, More than 40 \\
Q6 & How many times do you perform code review on others' code in a month? & 0, 1--5, 6--10, 11--20, 21--40, More than 40 \\
\midrule
\multicolumn{3}{@{}l}{\textbf{Part 2. Human-written comments}} \\
Q7 & Do you agree with the definition of this category? & Strongly Disagree, Disagree, Neutral, Agree, Strongly Agree \\
Q8 & How often do you encounter such comments? & Never, Rarely, Sometimes, Frequently, Always \\
Q9 & How does this type of comment impact the code review process? & Strongly Negatively, Negatively, Neutral, Positively, Strongly Positively \\
Q10 & Do you think it is a good idea to categorize code review comments according to this taxonomy? & Yes / No \\
Q11 & If no, would you please explain your reasoning? Are there categories you would add or remove? & Open-ended \\
\midrule
\multicolumn{3}{@{}l}{\textbf{Part 3. Comments from bots and agents}} \\
Q12 & How likely do you think it is for a bot/agent to generate code review comments of this type? & Never, Rarely, Sometimes, Frequently, Always \\
Q13 & How would a bot/agent-generated code review comment of this type affect the code review process? & Strongly Negatively, Negatively, Neutral, Positively, Strongly Positively \\
Q14 & Is it a good idea to use this taxonomy to categorize code review comments generated by bots/agents? & Yes / No \\
Q15 & If no, would you please explain your reasoning? Are there categories you would add or remove? & Open-ended \\
\midrule
\multicolumn{3}{@{}l}{\textbf{Part 4. Company practices and tools}} \\
Q16 & Does your company take preventative actions against low-quality code review comments? & Yes / No \\
Q17 & If yes, what kind of preventative actions does your company take to prevent low-quality code review comments? & Open-ended \\
Q18 & Would you be interested in using the following tools that are based on our taxonomy? & Select at least one: (1) A tool that classifies code review comments in real-time and gives constructive feedback, optionally including a repaired version of the comment. (2) An automated tool that classifies published code review comments in a project to analyze the code review behavior of reviewers. \\
Q19 & Are there other use cases for tools that are based on our taxonomy that you would be interested in using? & Open-ended \\
\bottomrule
\end{tabularx}
\end{table}

\end{document}

%% file: related_work.tex
\subsection{Code Review Comment Taxonomies}\label{sec:related_taxonomies}
Prior work on code review comment taxonomies primarily focuses on categorizing the function, intent, or topic of the comments. \citet{zhixing} propose a two-level taxonomy of review comments with four first-level groups (Correctness, Decision, Management, Interaction) which contain 11 subcategories in total. This taxonomy focuses on the intent of the comment, i.e., the reviewer's goal for which the comment is written. \citet{journal_classification} introduce a 12-category taxonomy (e.g., code design, style, logic, API, documentation, compatibility, rule definition), derived by analyzing code review comments made on the Wireshark project. This taxonomy focuses on the topic of the comment, i.e., the aspect of code/process that the comment concerns. However, in contrast to our approach, these taxonomies do not make judgments about the quality of the comments.

There are works that include categories capturing quality issues, but the granularity of the issues in these taxonomies is limited. In their investigation of qualities that make code review comments useful, \citet{what_makes_a_code_review_useful} introduce a taxonomy which includes \emph{False Positive} as a category. This category captures comments that point to problems that do not exist. Similarly, while investigating code review automation, \citet{tufano_code_review_automation} identify categories of problematic instances that should be discarded from training and evaluation. These include categories such as \emph{Unclear Comment} and \emph{No change asked}. There are also studies that quantitatively classify comments according to quality attributes, though they do not employ a qualitative, taxonomical framework~\citep{EvaCRC, chen_clear_crc}.

\subsection{Quality-Focused Code Review Datasets}
\label{sec:noise_datasets}
Previous research on quality-focused code review datasets has largely aimed at either systematically annotating comments according to specific quality attributes or refining large corpora of comments to reduce noise and improve dataset reliability.

\citet{EvaCRC} introduce a quality-oriented dataset and an explainable grading scheme for code review comments. They define four context-independent attributes—\emph{emotion}, \emph{question}, \emph{evaluation}, and \emph{suggestion}—and map them to four quality tiers (\emph{poor}, \emph{acceptable}, \emph{good}, \emph{excellent}) to provide reasoned feedback rather than a binary useful/not-useful label. The attributes are derived via triangulation of standards and prior literature, validated on real comments, and operationalized with 16 exemplar mapping rules. In an industrial case study, they annotate 17{,}000 inline comments with an imbalanced tier distribution (\emph{acceptable} 45\%, \emph{good} 38\%, \emph{excellent} 16\%, \emph{poor} 1\%). For automation, their BERT-based multi-label classifier outperforms RF, CNN/RNN, and Transformer baselines, reaching per-attribute F1 of 0.82 (\emph{emotion}), 0.94 (\emph{question}), 0.75 (\emph{evaluation}), and 0.92 (\emph{suggestion}); grade-level macro-F1 is highest for \emph{excellent} (0.79) and lowest for \emph{poor} (0.48). Practitioner interviews motivate exposing confidence scores and error-correction rules (e.g., limiting the grade under negative emotion) to improve interpretability and trust.

\citet{tufano_dataset} explicitly target dataset noise to produce a clean training corpus. They manually annotated 1875 line-linked review comments as relevant or irrelevant using dual annotation with majority resolution, yielding 1676 relevant and 199 irrelevant items. They evaluated n-gram features with Random Forest, J48, and Bayesian Network classifiers in Weka, applying SMOTE for class balancing and feature selection. The best model achieved 91.6\% precision on the relevant class, a modest improvement over the 89\% base rate. They furthermore designed simple keyword heuristics, tuning on 70\% of the labeled set and evaluating on the remaining 30\%; the heuristic filter reached 93.4\% precision for retaining relevant comments and was adopted as a preprocessing step to remove noisy comments from downstream corpora.

\citet{turzo_dataset} construct a labeled corpus for OpenStack Nova by performing dual annotation with adjudication, achieving Cohen's Kappa of 0.68. They adopt a taxonomy derived from prior work~\citep{what_makes_a_code_review_useful} with 17 subcategories grouped under five high-level classes: \emph{Functional}, \emph{Refactoring}, \emph{Documentation}, \emph{Discussion}, and \emph{False Positive}. They report a final labeled set of 1{,}828 comments in the paper, while the accompanying replication package contains 1{,}829 labeled comments\footnote{\url{https://github.com/WSU-SEAL/CR-classification-ESEM23}}. Within the labeled set, they report 158 \emph{False Positive} comments. In their scheme, \emph{False Positive} denotes an invalid concern where the raised issue is not actually present, which is a concrete source of dataset noise that must be flagged or filtered when building a clean corpus for downstream repair.

\citet{curated_code_reviews} diagnose noise in a 176{,}613-item, multilingual code-review corpus and use Llama-3.1-70B as an LLM judge to score each comment for relevance, clarity, and conciseness while categorizing type, nature, and civility. Rather than relying on superficial heuristics, they apply a semantics-aware filter: using a relevance threshold of four out of ten, they remove 5{,}895 low-relevance comments ($\approx$3.3\%), yielding a curated set of 170{,}718 items. Examples of removed comments include vague or vacuous remarks such as “Need some edit here?”, “Same here etc :)”, and “This is gross.” Reliability of the automatic judgments is supported by a two-annotator sanity check with high agreement: Cohen’s $\kappa=1.00$ for civility, $0.88$ for type, $0.82$ for nature, and $\kappa=0.85$ (relevance), $0.76$ (conciseness), $0.64$ (clarity).

\citet{too_noisy_to_learn} target residual noise in open-source code-review datasets and show that heuristic and SVM-based cleaning still leaves many vague or non-actionable comments that degrade training (e.g., CodeReviewer~\citep{acr_automating_code_review_activities_by_large_scale_pre_training}). They argue for semantic, context-aware filtering and motivate it with concrete failures of prior rules. The paper reports that only 64\% of sampled training comments in CodeReviewer are valid; applying LLM classifiers to retain valid items yields precision between 66\% and 85\% and raises the valid ratio in the corpus to about 85\% while reducing the training size by 25--66\%. Models fine-tuned on the cleaned data improve BLEU-4 by 7.5--13\% overall and by 12.4--13.0\% on valid subsets; manual evaluation and large-scale proxies show quality gains up to 24\% in informativeness and 11\% in relevance. The study formalizes ``valid'' versus ``noisy'' review comments for cleaning, documents that earlier heuristics miss many remaining cases, and reports that the CodeReviewer test set still contains approximately 32\% noise.

\citet{predicting_usefulness_of_code_review_comments_rahman} curate an industrial dataset by sampling the 300 most recent inline review comments from each of four commercial systems at ``ABC Company'' via the GitHub API, then discarding PRs created for scaffolding, yielding \(n=1{,}116\) comments. Each comment is labeled as \emph{useful} if a subsequent commit modifies code within 1--10 lines of the comment; the final split is 55.53\% useful vs.\ 44.47\% non-useful. They analyze textual and reviewer-experience features and train RevHelper; a Random Forest reaches approximately \(66\%\) accuracy. The data are private and not publicly releasable.

\citet{chen_clear_crc} examine the clarity of code-review comments in open-source projects. They perform a literature review to generate a first set of potential attributes and refine them via open card sorting to produce a more refined set: relevance, informativeness, and expression. After a preliminary review with 11 industrial practitioners, they design a survey to generate evaluation criteria for each attribute. They manually annotate 2,438 code-diff/comment pairs across nine programming languages according to the generated criteria, achieving strong inter-rater agreement (Cohen’s Kappa = 0.87). They report that roughly 28.8\% of comments fall short on at least one attribute. Among the three attributes, lack of informativeness is the most common deficiency. Based on these findings, the authors propose ClearCRC, a framework for evaluating comment clarity, and benchmark deep learning, machine learning, pre-trained language models, and LLMs on balanced accuracy, precision, recall, and $F_1$ score. They find that pre-trained language models provide encouraging results, reaching a balanced accuracy of $73.04\%$ and $F_1$ score of up to $94.61\%$.

\citet{tufano_code_review_automation}\ provide a comprehensive assessment of current techniques for automating code review. They study two core tasks: \emph{code-to-comment} (C2NL), in which a model generates a review-style comment for a given code change, and \emph{code\&comment-to-code} (C\&NL2C), in which a model modifies the code to address a natural-language review comment. Their evaluation covers three representative systems (T5CR~\citep{acr_tufano}, COMMENTFINDER~\citep{comment_finder}, and CODEREVIEWER~\citep{acr_automating_code_review_activities_by_large_scale_pre_training}) spanning neural and IR-based methods and different granularities of code representation. By manually inspecting 2{,}291 predictions across these tools, they derive a fine-grained taxonomy of more than one hundred code-change types, showing that existing techniques perform best on ``low-hanging fruit'' changes (e.g., small refactorings, formatting, simple API adjustments) and degrade substantially as the required edits become larger or more semantically involved (e.g., bug fixes, cross-component refactorings, logging and performance issues).
 A key finding of their study, highly relevant to our work, is that the underlying datasets themselves are far from clean. In a dedicated research question on dataset quality, they report that 574 out of the 2{,}291 manually analyzed instances ($\approx 25\%$) are fundamentally problematic and should be discarded for both training and evaluation. These cases fall into recurring categories such as \emph{unclear comment} (the review text cannot be interpreted given the available code or conversational context), \emph{no change asked} (praise, chit-chat, or other comments that do not actually request a code modification), \emph{ignored comment} (the reviewer asks for a change, but the subsequent code revision does not address it), and \emph{wrong linking} (the mined comment is attached to an unrelated code snippet). They argue that such instances systematically bias empirical results and explicitly call for better dataset-cleaning pipelines and more reliable supervision signals for code review automation. Their analysis highlights that not only the code edits but also the quality, clarity, and actionability of human review comments are a major bottleneck for automated support, motivating our focus on a taxonomy and benchmark centered on faults in review comments themselves.

\subsection{Code Review Comment Classification}\label{sec:related_classification}
Prior research on code review comment classification has primarily focused on categorizing comments along various quality dimensions or taxonomies, emphasizing the identification of useful comments. Although our approach differs by classifying comments based on smell categories, the techniques they employ and many of the attributes they consider are relevant to our work.

\citet{toxic_review} introduce \emph{ToxiCR}, a supervised toxicity detector tailored to software engineering communications and trained on 19{,}651 code review comments from four open source software projects, of which 3{,}757 (\(\approx 19.1\%\)) are labeled toxic using a rubric adapted for professional OSS contexts. They evaluate 10 algorithms (5 classical/ensemble, 4 deep neural network, and 1 transformer-based) under 10-fold CV with five mandatory preprocessing steps (URL removal, contraction expansion, symbol removal, repetition and adversarial-pattern normalization) and three optional ones (identifier splitting, programming-keyword removal, and a profanity-count feature). The best model is BERT with keyword removal, achieving 
\(A = 95.8\%\) and 
\(F_{1,\text{toxic}} = 88.9\%\); a CPU-friendly Random Forest with profanity-count is within 
\(\sim 1\)--2 points. Cross-dataset tests on 4{,}140 Gitter messages yield 
\(\sim 0.86\) 
\(F_{1,\text{toxic}}\).
Error analysis of 856 misclassifications highlights pragmatic ``general errors,'' SE polysemy (\emph{kill}, \emph{die}), self-deprecation, and acronym collisions (\emph{WTF}).

\citet{turzo_dataset} build a deep, multi-input classifier for code review feedback that encodes the surrounding code context (\(\pm 10\) lines) and the comment text with CodeBERT, passes each through an LSTM, and combines the outputs with 27 engineered AST/change/file attributes before a dense softmax layer; labels follow a five-class taxonomy (\emph{Discussion}, \emph{Documentation}, \emph{Refactoring}, \emph{Functional}, \emph{False Positive}) derived from prior work \citep{what_makes_a_code_review_useful}. From OpenDev’s Gerrit, they sample 2,500 comments, obtain dual-annotator labels with \(\kappa = 0.68\) and adjudication, then exclude 672 non--source-file items to yield 1,828 comments. Under 10-fold cross-validation, their best model (CodeBERT for both code and comment) attains 59.3\% accuracy and outperforms a replication of prior work~\citep{fregnan_what_happens_in_my_code_reviews}'s classical ML approach by +18.7 points in accuracy; using BERT for comments is \(\sim 10\) points worse, likely because many comments embed code. Error analysis shows systematic confusion between \emph{Discussion} and \emph{Refactoring} and weak performance on \emph{False Positive} due to class imbalance. This work is directly relevant to our \emph{classification} subsection.

\citet{rahman2024} proposes \emph{RefineCode}, a pipeline that first classifies PR review comments as \emph{actionable} versus \emph{non-actionable}, and then assists resolution via similar-review retrieval, Stack Overflow linking, and an LLM chatbot. The study builds an industrial corpus of 9,500 review comments from five private GitHub projects collected in Jan--Nov 2019; 44 developers were invited to label comments and 8 participated (approximately 18\%), yielding 4,313 actionable versus 5,187 non-actionable instances. Feature sets include TF--IDF with n-grams and sentence embeddings (Sentence-BERT, USE, Mirror-BERT); baselines (SVM, Random Forest, Logistic Regression) are compared against fine-tuned transformers. The best detector is BERT with $F_1 = 0.96$ (DistilBERT $F_1 = 0.95$); strong traditional baselines reach $F_1 \approx 0.95$. RefineCode uses cosine similarity to surface prior in-organization reviews, NER and chunking to form Stack Overflow queries, and a StableBeluga/Llama2-based chatbot to propose example-driven fixes.

%% file: main.bbl

\begin{thebibliography}{42}


\ifx \showCODEN    \undefined \def \showCODEN     #1{\unskip}     \fi
\ifx \showDOI      \undefined \def \showDOI       #1{#1}\fi
\ifx \showISBNx    \undefined \def \showISBNx     #1{\unskip}     \fi
\ifx \showISBNxiii \undefined \def \showISBNxiii  #1{\unskip}     \fi
\ifx \showISSN     \undefined \def \showISSN      #1{\unskip}     \fi
\ifx \showLCCN     \undefined \def \showLCCN      #1{\unskip}     \fi
\ifx \shownote     \undefined \def \shownote      #1{#1}          \fi
\ifx \showarticletitle \undefined \def \showarticletitle #1{#1}   \fi
\ifx \showURL      \undefined \def \showURL       {\relax}        \fi
\providecommand\bibfield[2]{#2}
\providecommand\bibinfo[2]{#2}
\providecommand\natexlab[1]{#1}
\providecommand\showeprint[2][]{arXiv:#2}

\bibitem[Bacchelli and Bird(2013)]%
        {modern_code_review_bacchelli_intro}
\bibfield{author}{\bibinfo{person}{Alberto Bacchelli} {and}
  \bibinfo{person}{Christian Bird}.} \bibinfo{year}{2013}\natexlab{}.
\newblock \showarticletitle{Expectations, outcomes, and challenges of modern
  code review}. In \bibinfo{booktitle}{\emph{Proceedings of the 2013
  International Conference on Software Engineering}} (San Francisco, CA, USA)
  \emph{(\bibinfo{series}{ICSE '13})}. \bibinfo{publisher}{IEEE Press},
  \bibinfo{pages}{712--721}.
\newblock
\showISBNx{9781467330763}


\bibitem[Bosu et~al\mbox{.}(2017)]%
        {bosu2017_process_aspects_code_review}
\bibfield{author}{\bibinfo{person}{Amiangshu Bosu}, \bibinfo{person}{Jeffrey~C.
  Carver}, \bibinfo{person}{Christian Bird}, \bibinfo{person}{Jonathan Orbeck},
  {and} \bibinfo{person}{Christopher Chockley}.}
  \bibinfo{year}{2017}\natexlab{}.
\newblock \showarticletitle{Process Aspects and Social Dynamics of Contemporary
  Code Review: Insights from Open Source Development and Industrial Practice at
  Microsoft}.
\newblock \bibinfo{journal}{\emph{IEEE Trans. Softw. Eng.}}
  \bibinfo{volume}{43}, \bibinfo{number}{1} (\bibinfo{date}{Jan.}
  \bibinfo{year}{2017}), \bibinfo{pages}{56--75}.
\newblock
\showISSN{0098-5589}
\urldef\tempurl%
\url{https://doi.org/10.1109/TSE.2016.2576451}
\showDOI{\tempurl}


\bibitem[Bosu et~al\mbox{.}(2015)]%
        {bosu2015useful}
\bibfield{author}{\bibinfo{person}{Amiangshu Bosu}, \bibinfo{person}{Michaela
  Greiler}, {and} \bibinfo{person}{Christian Bird}.}
  \bibinfo{year}{2015}\natexlab{}.
\newblock \showarticletitle{Characteristics of useful code reviews: an
  empirical study at Microsoft}. In \bibinfo{booktitle}{\emph{Proceedings of
  the 12th Working Conference on Mining Software Repositories}} (Florence,
  Italy) \emph{(\bibinfo{series}{MSR '15})}. \bibinfo{publisher}{IEEE Press},
  \bibinfo{pages}{146--156}.
\newblock
\showISBNx{9780769555942}


\bibitem[{\c{C}}a{\u{g}}lar et~al\mbox{.}(2026)]%
        {semihalar_2026_automated}
\bibfield{author}{\bibinfo{person}{Semih {\c{C}}a{\u{g}}lar},
  \bibinfo{person}{{\c{S}}{\"u}kr{\"u}~Eren G{\"o}k{\i}rmak}, {and}
  \bibinfo{person}{Eray T{\"u}z{\"u}n}.} \bibinfo{year}{2026}\natexlab{}.
\newblock \showarticletitle{Automated Classification of Human Code Review
  Comments with Large Language Models}. In
  \bibinfo{booktitle}{\emph{International Conference on Evaluation and
  Assessment in Software Engineering}} (Glasgow, United Kingdom)
  \emph{(\bibinfo{series}{EASE '26})}. \bibinfo{publisher}{ACM},
  \bibinfo{address}{New York, NY, USA}, \bibinfo{numpages}{11}~pages.
\newblock
\showISBNx{979-8-4007-2348-3}
\urldef\tempurl%
\url{https://doi.org/10.1145/3816483.3816493}
\showDOI{\tempurl}
\newblock
\shownote{To appear}.


\bibitem[Chang et~al\mbox{.}(2024)]%
        {survey_evaluation_large_language_models_chang}
\bibfield{author}{\bibinfo{person}{Yupeng Chang}, \bibinfo{person}{Xu Wang},
  \bibinfo{person}{Jindong Wang}, \bibinfo{person}{Yuan Wu},
  \bibinfo{person}{Linyi Yang}, \bibinfo{person}{Kaijie Zhu},
  \bibinfo{person}{Hao Chen}, \bibinfo{person}{Xiaoyuan Yi},
  \bibinfo{person}{Cunxiang Wang}, \bibinfo{person}{Yidong Wang},
  \bibinfo{person}{Wei Ye}, \bibinfo{person}{Yue Zhang}, \bibinfo{person}{Yi
  Chang}, \bibinfo{person}{Philip~S. Yu}, \bibinfo{person}{Qiang Yang}, {and}
  \bibinfo{person}{Xing Xie}.} \bibinfo{year}{2024}\natexlab{}.
\newblock \showarticletitle{A Survey on Evaluation of Large Language Models}.
\newblock \bibinfo{journal}{\emph{ACM Trans. Intell. Syst. Technol.}}
  \bibinfo{volume}{15}, \bibinfo{number}{3}, Article \bibinfo{articleno}{39}
  (\bibinfo{date}{March} \bibinfo{year}{2024}), \bibinfo{numpages}{45}~pages.
\newblock
\showISSN{2157-6904}
\urldef\tempurl%
\url{https://doi.org/10.1145/3641289}
\showDOI{\tempurl}


\bibitem[Chen et~al\mbox{.}(2025)]%
        {chen_clear_crc}
\bibfield{author}{\bibinfo{person}{Junkai Chen}, \bibinfo{person}{Zhenhao Li},
  \bibinfo{person}{Qiheng Mao}, \bibinfo{person}{Xing Hu}, \bibinfo{person}{Kui
  Liu}, {and} \bibinfo{person}{Xin Xia}.} \bibinfo{year}{2025}\natexlab{}.
\newblock \showarticletitle{Understanding Practitioners' Expectations on Clear
  Code Review Comments}.
\newblock \bibinfo{journal}{\emph{Proc. ACM Softw. Eng.}} \bibinfo{volume}{2},
  \bibinfo{number}{ISSTA}, Article \bibinfo{articleno}{ISSTA056}
  (\bibinfo{date}{June} \bibinfo{year}{2025}), \bibinfo{numpages}{23}~pages.
\newblock
\urldef\tempurl%
\url{https://doi.org/10.1145/3728931}
\showDOI{\tempurl}


\bibitem[Chen et~al\mbox{.}(2024)]%
        {bge-m3}
\bibfield{author}{\bibinfo{person}{Jianlv Chen}, \bibinfo{person}{Shitao Xiao},
  \bibinfo{person}{Peitian Zhang}, \bibinfo{person}{Kun Luo},
  \bibinfo{person}{Defu Lian}, {and} \bibinfo{person}{Zheng Liu}.}
  \bibinfo{year}{2024}\natexlab{}.
\newblock \bibinfo{title}{BGE M3-Embedding: Multi-Lingual, Multi-Functionality,
  Multi-Granularity Text Embeddings Through Self-Knowledge Distillation}.
\newblock
\newblock
\showeprint[arxiv]{2402.03216}~[cs.CL]


\bibitem[Cihan et~al\mbox{.}(2025)]%
        {umutcihanpaper}
\bibfield{author}{\bibinfo{person}{Umut Cihan}, \bibinfo{person}{Vahid
  Haratian}, \bibinfo{person}{Arda I{\c{c}}{\"o}z}, \bibinfo{person}{Mert~Kaan
  G{\"u}l}, \bibinfo{person}{{\"O}mercan Devran},
  \bibinfo{person}{Emircan~Furkan Bayendur}, \bibinfo{person}{Baykal~Mehmet
  U{\c{c}}ar}, {and} \bibinfo{person}{Eray T{\"u}z{\"u}n}.}
  \bibinfo{year}{2025}\natexlab{}.
\newblock \showarticletitle{Automated Code Review in Practice}. In
  \bibinfo{booktitle}{\emph{2025 IEEE/ACM 47th International Conference on
  Software Engineering: Software Engineering in Practice (ICSE-SEIP)}}.
  \bibinfo{pages}{425--436}.
\newblock
\urldef\tempurl%
\url{https://doi.org/10.1109/ICSE-SEIP66354.2025.00043}
\showDOI{\tempurl}


\bibitem[Cohen(1960)]%
        {cohen_1960}
\bibfield{author}{\bibinfo{person}{Jacob Cohen}.}
  \bibinfo{year}{1960}\natexlab{}.
\newblock \showarticletitle{A Coefficient of Agreement for Nominal Scales}.
\newblock \bibinfo{journal}{\emph{Educational and Psychological Measurement}}
  \bibinfo{volume}{20}, \bibinfo{number}{1} (\bibinfo{date}{Apr}
  \bibinfo{year}{1960}), \bibinfo{pages}{37--46}.
\newblock
\urldef\tempurl%
\url{https://doi.org/10.1177/001316446002000104}
\showDOI{\tempurl}


\bibitem[Czerwonka et~al\mbox{.}(2015)]%
        {code_reviews_slows_us}
\bibfield{author}{\bibinfo{person}{Jacek Czerwonka}, \bibinfo{person}{Michaela
  Greiler}, {and} \bibinfo{person}{Jack Tilford}.}
  \bibinfo{year}{2015}\natexlab{}.
\newblock \showarticletitle{Code Reviews Do Not Find Bugs. How the Current Code
  Review Best Practice Slows Us Down}. In \bibinfo{booktitle}{\emph{2015
  IEEE/ACM 37th IEEE International Conference on Software Engineering}},
  Vol.~\bibinfo{volume}{2}. \bibinfo{pages}{27--28}.
\newblock
\urldef\tempurl%
\url{https://doi.org/10.1109/ICSE.2015.131}
\showDOI{\tempurl}


\bibitem[DeepSeek-AI et~al\mbox{.}(2026)]%
        {deepseek_v4_pro}
\bibfield{author}{\bibinfo{person}{DeepSeek-AI}, \bibinfo{person}{Anyi Xu},
  \bibinfo{person}{Bangcai Lin}, \bibinfo{person}{Bing Xue},
  \bibinfo{person}{Bingxuan Wang}, \bibinfo{person}{Bingzheng Xu},
  \bibinfo{person}{Bochao Wu}, \bibinfo{person}{Bowei Zhang},
  \bibinfo{person}{Chaofan Lin}, \bibinfo{person}{Chen Dong},
  \bibinfo{person}{Chenchen Ling}, \bibinfo{person}{Chengda Lu},
  \bibinfo{person}{Chenggang Zhao}, \bibinfo{person}{Chengqi Deng},
  \bibinfo{person}{Chengyu Hou}, \bibinfo{person}{Chenhao Xu},
  \bibinfo{person}{Chenze Shao}, \bibinfo{person}{Chong Ruan},
  \bibinfo{person}{Conner Sun}, \bibinfo{person}{Damai Dai},
  \bibinfo{person}{Daya Guo}, \bibinfo{person}{Dejian Yang},
  \bibinfo{person}{Deli Chen}, \bibinfo{person}{Donghao Li},
  \bibinfo{person}{Dongjie Ji}, \bibinfo{person}{Erhang Li},
  \bibinfo{person}{Fang Wei}, \bibinfo{person}{Fangyun Lin},
  \bibinfo{person}{Fangzhou Yuan}, \bibinfo{person}{Feiyu Xia},
  \bibinfo{person}{Fucong Dai}, \bibinfo{person}{Guangbo Hao},
  \bibinfo{person}{Guanting Chen}, \bibinfo{person}{Guoai Cao},
  \bibinfo{person}{Guolai Meng}, \bibinfo{person}{Guowei Li},
  \bibinfo{person}{Han Yu}, \bibinfo{person}{Han Zhang},
  \bibinfo{person}{Hanwei Xu}, \bibinfo{person}{Hao Li},
  \bibinfo{person}{Haofen Liang}, \bibinfo{person}{Haoling Zhang},
  \bibinfo{person}{Haoming Luo}, \bibinfo{person}{Haoran Wei},
  \bibinfo{person}{Haotian Yuan}, \bibinfo{person}{Haowei Zhang},
  \bibinfo{person}{Haowen Luo}, \bibinfo{person}{Haoyu Chen},
  \bibinfo{person}{Haozhe Ji}, \bibinfo{person}{Hengqing Zhang},
  \bibinfo{person}{Honghui Ding}, \bibinfo{person}{Hongxuan Tang},
  \bibinfo{person}{Huanqi Cao}, \bibinfo{person}{Huazuo Gao},
  \bibinfo{person}{Hui Qu}, \bibinfo{person}{Hui Zeng}, \bibinfo{person}{J
  Yang}, \bibinfo{person}{JQ Zhu}, \bibinfo{person}{Jia Luo},
  \bibinfo{person}{Jia Song}, \bibinfo{person}{Jia Yu},
  \bibinfo{person}{Jialiang Huang}, \bibinfo{person}{Jialu Cai},
  \bibinfo{person}{Jian Liang}, \bibinfo{person}{Jiangting Zhou},
  \bibinfo{person}{Jiasheng Ye}, \bibinfo{person}{Jiashi Li},
  \bibinfo{person}{Jiaxin Xu}, \bibinfo{person}{Jiewen Hu},
  \bibinfo{person}{Jieyu Yang}, \bibinfo{person}{Jin Chen},
  \bibinfo{person}{Jin Yan}, \bibinfo{person}{Jingchang Chen},
  \bibinfo{person}{Jingli Zhou}, \bibinfo{person}{Jingting Xiang},
  \bibinfo{person}{Jingyang Yuan}, \bibinfo{person}{Jingyuan Cheng},
  \bibinfo{person}{Jingzi Zhou}, \bibinfo{person}{Jinhua Zhu},
  \bibinfo{person}{Jiping Yu}, \bibinfo{person}{Joseph Sun},
  \bibinfo{person}{Jun Ran}, \bibinfo{person}{Junguang Jiang},
  \bibinfo{person}{Junjie Qiu}, \bibinfo{person}{Junlong Li},
  \bibinfo{person}{Junmin Zheng}, \bibinfo{person}{Junxiao Song},
  \bibinfo{person}{Kai Dong}, \bibinfo{person}{Kaige Gao},
  \bibinfo{person}{Kang Guan}, \bibinfo{person}{Kexing Zhou},
  \bibinfo{person}{Kezhao Huang}, \bibinfo{person}{Kuai Yu},
  \bibinfo{person}{Lean Wang}, \bibinfo{person}{Lecong Zhang},
  \bibinfo{person}{Lei Wang}, \bibinfo{person}{Leyi Xia}, \bibinfo{person}{Li
  Zhang}, \bibinfo{person}{Liang Zhao}, \bibinfo{person}{Lihua Guo},
  \bibinfo{person}{Lingxiao Luo}, \bibinfo{person}{Linwang Ma},
  \bibinfo{person}{Linyan Zhu}, \bibinfo{person}{Litong Wang},
  \bibinfo{person}{Liyu Cai}, \bibinfo{person}{Liyue Zhang},
  \bibinfo{person}{Longhao Chen}, \bibinfo{person}{MS Di}, \bibinfo{person}{MY
  Xu}, \bibinfo{person}{Max Mei}, \bibinfo{person}{Miaojun Wang},
  \bibinfo{person}{Mingchuan Zhang}, \bibinfo{person}{Minghua Zhang},
  \bibinfo{person}{Minghui Tang}, \bibinfo{person}{Mingming Li},
  \bibinfo{person}{Mingxu Zhou}, \bibinfo{person}{Minmin Han},
  \bibinfo{person}{Ning Wang}, \bibinfo{person}{Panpan Huang},
  \bibinfo{person}{Panpan Wang}, \bibinfo{person}{Peixin Cong},
  \bibinfo{person}{Peiyi Wang}, \bibinfo{person}{Peng Zhang},
  \bibinfo{person}{Qiancheng Wang}, \bibinfo{person}{Qihao Zhu},
  \bibinfo{person}{Qingyang Li}, \bibinfo{person}{Qinyu Chen},
  \bibinfo{person}{Qiushi Du}, \bibinfo{person}{Qiwei Jiang},
  \bibinfo{person}{Rui Tian}, \bibinfo{person}{Ruifan Xu},
  \bibinfo{person}{Ruijie Lu}, \bibinfo{person}{Ruiling Xu},
  \bibinfo{person}{Ruiqi Ge}, \bibinfo{person}{Ruisong Zhang},
  \bibinfo{person}{Ruizhe Pan}, \bibinfo{person}{Runji Wang},
  \bibinfo{person}{Runqian Chen}, \bibinfo{person}{Runqiu Yin},
  \bibinfo{person}{Runxin Xu}, \bibinfo{person}{Ruomeng Shen},
  \bibinfo{person}{Ruoyu Zhang}, \bibinfo{person}{Ruyi Chen},
  \bibinfo{person}{SH Liu}, \bibinfo{person}{Shanghao Lu},
  \bibinfo{person}{Shangmian Sun}, \bibinfo{person}{Shangyan Zhou},
  \bibinfo{person}{Shanhuang Chen}, \bibinfo{person}{Shaofei Cai},
  \bibinfo{person}{Shaoheng Nie}, \bibinfo{person}{Shaoqing Wu},
  \bibinfo{person}{Shaoyuan Chen}, \bibinfo{person}{Shengding Hu},
  \bibinfo{person}{Shengyu Liu}, \bibinfo{person}{Shiqiang Hu},
  \bibinfo{person}{Shirong Ma}, \bibinfo{person}{Shiyu Wang},
  \bibinfo{person}{Shuiping Yu}, \bibinfo{person}{Shunfeng Zhou},
  \bibinfo{person}{Shuting Pan}, \bibinfo{person}{Shuying Yu},
  \bibinfo{person}{Songyang Zhou}, \bibinfo{person}{Tao Ni},
  \bibinfo{person}{Tao Yun}, \bibinfo{person}{Tian Jin}, \bibinfo{person}{Tian
  Pei}, \bibinfo{person}{Tian Ye}, \bibinfo{person}{Tianle Lin},
  \bibinfo{person}{Tianran Ji}, \bibinfo{person}{Tianyi Cui},
  \bibinfo{person}{Tianyuan Yue}, \bibinfo{person}{Tingting Yu},
  \bibinfo{person}{Tun Wang}, \bibinfo{person}{W Zhang}, \bibinfo{person}{WL
  Xiao}, \bibinfo{person}{Wangding Zeng}, \bibinfo{person}{Wei An},
  \bibinfo{person}{Weilin Zhao}, \bibinfo{person}{Wen Liu},
  \bibinfo{person}{Wenfeng Liang}, \bibinfo{person}{Wenjie Pang},
  \bibinfo{person}{Wenjing Luo}, \bibinfo{person}{Wenjing Yao},
  \bibinfo{person}{Wenjun Gao}, \bibinfo{person}{Wenkai Yang},
  \bibinfo{person}{Wenlve Huang}, \bibinfo{person}{Wenqing Hou},
  \bibinfo{person}{Wentao Zhang}, \bibinfo{person}{Wenting Ma},
  \bibinfo{person}{Xi Gao}, \bibinfo{person}{Xiang He},
  \bibinfo{person}{Xiangwen Wang}, \bibinfo{person}{Xianzu Wang},
  \bibinfo{person}{Xiao Bi}, \bibinfo{person}{Xiaodong Liu},
  \bibinfo{person}{Xiaohan Wang}, \bibinfo{person}{Xiaokang Chen},
  \bibinfo{person}{Xiaokang Zhang}, \bibinfo{person}{Xiaotao Nie},
  \bibinfo{person}{Xiaowen Sun}, \bibinfo{person}{Xiaoxiang Wang},
  \bibinfo{person}{Xin Cheng}, \bibinfo{person}{Xin Liu}, \bibinfo{person}{Xin
  Xie}, \bibinfo{person}{Xingchao Liu}, \bibinfo{person}{Xingchen Liu},
  \bibinfo{person}{Xingkai Yu}, \bibinfo{person}{Xingyou Li},
  \bibinfo{person}{Xinyu Yang}, \bibinfo{person}{Xinyu Zhang},
  \bibinfo{person}{Xu Chen}, \bibinfo{person}{Xuanyu Wang},
  \bibinfo{person}{Xuecheng Su}, \bibinfo{person}{Xueyin Chen},
  \bibinfo{person}{Xuheng Lin}, \bibinfo{person}{Xuwei Fu}, \bibinfo{person}{YC
  Yan}, \bibinfo{person}{YQ Wang}, \bibinfo{person}{YW Ma},
  \bibinfo{person}{Yanfeng Luo}, \bibinfo{person}{Yang Zhang},
  \bibinfo{person}{Yanhong Xu}, \bibinfo{person}{Yanru Ma},
  \bibinfo{person}{Yanwen Huang}, \bibinfo{person}{Yao Li},
  \bibinfo{person}{Yao Li}, \bibinfo{person}{Yao Xu}, \bibinfo{person}{Yao
  Zhao}, \bibinfo{person}{Yaofeng Sun}, \bibinfo{person}{Yaohui Wang},
  \bibinfo{person}{Yi Qian}, \bibinfo{person}{Yi Shao}, \bibinfo{person}{Yi
  Yu}, \bibinfo{person}{Yichao Zhang}, \bibinfo{person}{Yifan Ding},
  \bibinfo{person}{Yifan Shi}, \bibinfo{person}{Yijia Wu},
  \bibinfo{person}{Yiliang Xiong}, \bibinfo{person}{Yiling Ma},
  \bibinfo{person}{Ying He}, \bibinfo{person}{Ying Tang}, \bibinfo{person}{Ying
  Zhou}, \bibinfo{person}{Yingjia Luo}, \bibinfo{person}{Yinmin Zhong},
  \bibinfo{person}{Yishi Piao}, \bibinfo{person}{Yisong Wang},
  \bibinfo{person}{Yixiang Zhang}, \bibinfo{person}{Yixiao Chen},
  \bibinfo{person}{Yixuan Tan}, \bibinfo{person}{Yixuan Wei},
  \bibinfo{person}{Yiyang Ma}, \bibinfo{person}{Yiyuan Liu},
  \bibinfo{person}{Yonglun Yang}, \bibinfo{person}{Yongqiang Guo},
  \bibinfo{person}{Yongtong Wu}, \bibinfo{person}{Yu Wu},
  \bibinfo{person}{YuKun Li}, \bibinfo{person}{Yuan Cheng},
  \bibinfo{person}{Yuan Ou}, \bibinfo{person}{Yuanfan Xu},
  \bibinfo{person}{Yuanhao Li}, \bibinfo{person}{Yuduan Wang},
  \bibinfo{person}{Yuehan Yang}, \bibinfo{person}{Yuer Xu},
  \bibinfo{person}{Yuhan Wu}, \bibinfo{person}{Yuhao Meng},
  \bibinfo{person}{Yuheng Zou}, \bibinfo{person}{Yukun Zha},
  \bibinfo{person}{Yunfan Xiong}, \bibinfo{person}{Yupeng Chen},
  \bibinfo{person}{Yuping Lin}, \bibinfo{person}{Yuqian Cao},
  \bibinfo{person}{Yuqian Wang}, \bibinfo{person}{Yushun Zhang},
  \bibinfo{person}{Yuting Yan}, \bibinfo{person}{Yutong Lin},
  \bibinfo{person}{Yuxian Gu}, \bibinfo{person}{Yuxiang Luo},
  \bibinfo{person}{Yuxiang You}, \bibinfo{person}{Yuxuan Liu},
  \bibinfo{person}{Yuxuan Zhou}, \bibinfo{person}{Yuyang Zhou},
  \bibinfo{person}{Yuzhen Huang}, \bibinfo{person}{ZF Wu},
  \bibinfo{person}{Zehao Wang}, \bibinfo{person}{Zehua Zhao},
  \bibinfo{person}{Zehui Ren}, \bibinfo{person}{Zekai Zhang},
  \bibinfo{person}{Zhangli Sha}, \bibinfo{person}{Zhe Fu}, \bibinfo{person}{Zhe
  Ju}, \bibinfo{person}{Zhean Xu}, \bibinfo{person}{Zhenda Xie},
  \bibinfo{person}{Zhengyan Zhang}, \bibinfo{person}{Zheren Gao},
  \bibinfo{person}{Zhewen Hao}, \bibinfo{person}{Zhibin Gou},
  \bibinfo{person}{Zhicheng Ma}, \bibinfo{person}{Zhigang Yan},
  \bibinfo{person}{Zhihong Shao}, \bibinfo{person}{Zhixian Huang},
  \bibinfo{person}{Zhixuan Chen}, \bibinfo{person}{Zhiyu Wu},
  \bibinfo{person}{Zhizhou Ren}, \bibinfo{person}{Zhongyu Wu},
  \bibinfo{person}{Zhuoshu Li}, \bibinfo{person}{Zhuping Zhang},
  \bibinfo{person}{Zian Xu}, \bibinfo{person}{Zihao Wang},
  \bibinfo{person}{Zihua Qu}, \bibinfo{person}{Zihui Gu},
  \bibinfo{person}{Zijia Zhu}, \bibinfo{person}{Zilin Li},
  \bibinfo{person}{Zipeng Zhang}, \bibinfo{person}{Ziwei Xie},
  \bibinfo{person}{Ziyi Gao}, \bibinfo{person}{Ziyi Wan},
  \bibinfo{person}{Zizheng Pan}, {and} \bibinfo{person}{Zongqing Yao}.}
  \bibinfo{year}{2026}\natexlab{}.
\newblock \bibinfo{title}{DeepSeek-V4: Towards Highly Efficient Million-Token
  Context Intelligence}.
\newblock
\newblock
\showeprint[arxiv]{2606.19348}~[cs.CL]
\urldef\tempurl%
\url{https://arxiv.org/abs/2606.19348}
\showURL{%
\tempurl}


\bibitem[Fagan(1976)]%
        {fagan_inspection}
\bibfield{author}{\bibinfo{person}{M.~E. Fagan}.}
  \bibinfo{year}{1976}\natexlab{}.
\newblock \showarticletitle{Design and code inspections to reduce errors in
  program development}.
\newblock \bibinfo{journal}{\emph{IBM Syst. J.}} \bibinfo{volume}{15},
  \bibinfo{number}{3} (\bibinfo{date}{Sept.} \bibinfo{year}{1976}),
  \bibinfo{pages}{182--211}.
\newblock
\showISSN{0018-8670}
\urldef\tempurl%
\url{https://doi.org/10.1147/sj.153.0182}
\showDOI{\tempurl}


\bibitem[Ferreira et~al\mbox{.}(2021)]%
        {the_stfu_phenomenon}
\bibfield{author}{\bibinfo{person}{Isabella Ferreira}, \bibinfo{person}{Jinghui
  Cheng}, {and} \bibinfo{person}{Bram Adams}.} \bibinfo{year}{2021}\natexlab{}.
\newblock \showarticletitle{The "Shut the f**k up" Phenomenon: Characterizing
  Incivility in Open Source Code Review Discussions}.
\newblock \bibinfo{journal}{\emph{Proc. ACM Hum.-Comput. Interact.}}
  \bibinfo{volume}{5}, \bibinfo{number}{CSCW2}, Article
  \bibinfo{articleno}{353} (\bibinfo{date}{Oct.} \bibinfo{year}{2021}),
  \bibinfo{numpages}{35}~pages.
\newblock
\urldef\tempurl%
\url{https://doi.org/10.1145/3479497}
\showDOI{\tempurl}


\bibitem[Fregnan et~al\mbox{.}(2022)]%
        {fregnan_what_happens_in_my_code_reviews}
\bibfield{author}{\bibinfo{person}{Enrico Fregnan}, \bibinfo{person}{Fernando
  Petrulio}, \bibinfo{person}{Linda Di~Geronimo}, {and}
  \bibinfo{person}{Alberto Bacchelli}.} \bibinfo{year}{2022}\natexlab{}.
\newblock \showarticletitle{What happens in my code reviews? An investigation
  on automatically classifying review changes}.
\newblock \bibinfo{journal}{\emph{Empirical Softw. Engg.}}
  \bibinfo{volume}{27}, \bibinfo{number}{4} (\bibinfo{date}{July}
  \bibinfo{year}{2022}), \bibinfo{numpages}{43}~pages.
\newblock
\showISSN{1382-3256}
\urldef\tempurl%
\url{https://doi.org/10.1007/s10664-021-10075-5}
\showDOI{\tempurl}


\bibitem[Hong et~al\mbox{.}(2022)]%
        {comment_finder}
\bibfield{author}{\bibinfo{person}{Yang Hong}, \bibinfo{person}{Chakkrit
  Tantithamthavorn}, \bibinfo{person}{Patanamon Thongtanunam}, {and}
  \bibinfo{person}{Aldeida Aleti}.} \bibinfo{year}{2022}\natexlab{}.
\newblock \showarticletitle{CommentFinder: a simpler, faster, more accurate
  code review comments recommendation}. In
  \bibinfo{booktitle}{\emph{Proceedings of the 30th ACM Joint European Software
  Engineering Conference and Symposium on the Foundations of Software
  Engineering}} (Singapore, Singapore) \emph{(\bibinfo{series}{ESEC/FSE
  2022})}. \bibinfo{publisher}{Association for Computing Machinery},
  \bibinfo{address}{New York, NY, USA}, \bibinfo{pages}{507--519}.
\newblock
\showISBNx{9781450394130}
\urldef\tempurl%
\url{https://doi.org/10.1145/3540250.3549119}
\showDOI{\tempurl}


\bibitem[Khattab et~al\mbox{.}(2024)]%
        {dspy}
\bibfield{author}{\bibinfo{person}{Omar Khattab}, \bibinfo{person}{Arnav
  Singhvi}, \bibinfo{person}{Paridhi Maheshwari}, \bibinfo{person}{Zhiyuan
  Zhang}, \bibinfo{person}{Keshav Santhanam}, \bibinfo{person}{Sri
  Vardhamanan}, \bibinfo{person}{Saiful Haq}, \bibinfo{person}{Ashutosh
  Sharma}, \bibinfo{person}{Thomas~T. Joshi}, \bibinfo{person}{Hanna Moazam},
  \bibinfo{person}{Heather Miller}, \bibinfo{person}{Matei Zaharia}, {and}
  \bibinfo{person}{Christopher Potts}.} \bibinfo{year}{2024}\natexlab{}.
\newblock \showarticletitle{DSPy: Compiling Declarative Language Model Calls
  into State-of-the-Art Pipelines}. In \bibinfo{booktitle}{\emph{The Twelfth
  International Conference on Learning Representations}}.
\newblock


\bibitem[Kitchenham and Pfleeger(2008)]%
        {kitchenham_pfleeger_survey}
\bibfield{author}{\bibinfo{person}{Barbara~A. Kitchenham} {and}
  \bibinfo{person}{Shari~L. Pfleeger}.} \bibinfo{year}{2008}\natexlab{}.
\newblock \showarticletitle{Personal Opinion Surveys}.
\newblock In \bibinfo{booktitle}{\emph{Guide to Advanced Empirical Software
  Engineering}}, \bibfield{editor}{\bibinfo{person}{Forrest Shull},
  \bibinfo{person}{Janice Singer}, {and} \bibinfo{person}{Dag I.~K.
  Sj{\o}berg}} (Eds.). \bibinfo{publisher}{Springer London},
  \bibinfo{address}{London}, \bibinfo{pages}{63--92}.
\newblock
\urldef\tempurl%
\url{https://doi.org/10.1007/978-1-84800-044-5_3}
\showDOI{\tempurl}


\bibitem[Landis and Koch(1977)]%
        {landis_koch_1977}
\bibfield{author}{\bibinfo{person}{J.~Richard Landis} {and}
  \bibinfo{person}{Gary~G. Koch}.} \bibinfo{year}{1977}\natexlab{}.
\newblock \showarticletitle{The Measurement of Observer Agreement for
  Categorical Data}.
\newblock \bibinfo{journal}{\emph{Biometrics}} \bibinfo{volume}{33},
  \bibinfo{number}{1} (\bibinfo{year}{1977}), \bibinfo{pages}{159--174}.
\newblock
\urldef\tempurl%
\url{https://doi.org/10.2307/2529310}
\showDOI{\tempurl}


\bibitem[Li et~al\mbox{.}(2022)]%
        {acr_automating_code_review_activities_by_large_scale_pre_training}
\bibfield{author}{\bibinfo{person}{Zhiyu Li}, \bibinfo{person}{Shuai Lu},
  \bibinfo{person}{Daya Guo}, \bibinfo{person}{Nan Duan},
  \bibinfo{person}{Shailesh Jannu}, \bibinfo{person}{Grant Jenks},
  \bibinfo{person}{Deep Majumder}, \bibinfo{person}{Jared Green},
  \bibinfo{person}{Alexey Svyatkovskiy}, \bibinfo{person}{Shengyu Fu}, {and}
  \bibinfo{person}{Neel Sundaresan}.} \bibinfo{year}{2022}\natexlab{}.
\newblock \showarticletitle{Automating code review activities by large-scale
  pre-training}. In \bibinfo{booktitle}{\emph{Proceedings of the 30th ACM Joint
  European Software Engineering Conference and Symposium on the Foundations of
  Software Engineering}} (Singapore, Singapore)
  \emph{(\bibinfo{series}{ESEC/FSE 2022})}. \bibinfo{publisher}{Association for
  Computing Machinery}, \bibinfo{address}{New York, NY, USA},
  \bibinfo{pages}{1035--1047}.
\newblock
\showISBNx{9781450394130}
\urldef\tempurl%
\url{https://doi.org/10.1145/3540250.3549081}
\showDOI{\tempurl}


\bibitem[Li et~al\mbox{.}(2017)]%
        {zhixing}
\bibfield{author}{\bibinfo{person}{Zhixing Li}, \bibinfo{person}{Yue Yu},
  \bibinfo{person}{Gang Yin}, \bibinfo{person}{Tao Wang},
  \bibinfo{person}{Qiang Fan}, {and} \bibinfo{person}{Huaimin Wang}.}
  \bibinfo{year}{2017}\natexlab{}.
\newblock \showarticletitle{Automatic Classification of Review Comments in
  Pull-based Development Model}. In \bibinfo{booktitle}{\emph{Proceedings of
  The 29th International Conference on Software Engineering and Knowledge
  Engineering}}. \bibinfo{pages}{572--577}.
\newblock
\urldef\tempurl%
\url{https://doi.org/10.18293/SEKE2017-039}
\showDOI{\tempurl}


\bibitem[Liu et~al\mbox{.}(2025)]%
        {too_noisy_to_learn}
\bibfield{author}{\bibinfo{person}{Chunhua Liu}, \bibinfo{person}{Hong~Yi Lin},
  {and} \bibinfo{person}{Patanamon Thongtanunam}.}
  \bibinfo{year}{2025}\natexlab{}.
\newblock \showarticletitle{Too Noisy To Learn: Enhancing Data Quality for Code
  Review Comment Generation}. In \bibinfo{booktitle}{\emph{2025 IEEE/ACM 22nd
  International Conference on Mining Software Repositories (MSR)}}.
  \bibinfo{pages}{236--248}.
\newblock
\showISSN{2574-3864}
\urldef\tempurl%
\url{https://doi.org/10.1109/MSR66628.2025.00043}
\showDOI{\tempurl}


\bibitem[Liu et~al\mbox{.}(2023)]%
        {contextdilution-lost-in-the-middle}
\bibfield{author}{\bibinfo{person}{Nelson~F. Liu}, \bibinfo{person}{Kevin Lin},
  \bibinfo{person}{John Hewitt}, \bibinfo{person}{Ashwin Paranjape},
  \bibinfo{person}{Michele Bevilacqua}, \bibinfo{person}{Fabio Petroni}, {and}
  \bibinfo{person}{Percy Liang}.} \bibinfo{year}{2023}\natexlab{}.
\newblock \bibinfo{title}{Lost in the Middle: How Language Models Use Long
  Contexts}.
\newblock
\newblock
\showeprint[arxiv]{2307.03172}~[cs.CL]
\urldef\tempurl%
\url{https://arxiv.org/abs/2307.03172}
\showURL{%
\tempurl}


\bibitem[{Meta AI}(2024)]%
        {meta_llama_3.3_70b_instruct}
\bibfield{author}{\bibinfo{person}{{Meta AI}}.}
  \bibinfo{year}{2024}\natexlab{}.
\newblock \bibinfo{title}{LLaMA 3.3 70B Instruct}.
\newblock
  \bibinfo{howpublished}{\url{https://huggingface.co/meta-llama/Llama-3.3-70B-Instruct}}.
\newblock
\newblock
\shownote{Accessed: 2026-01-13}.


\bibitem[Ochodek et~al\mbox{.}(2022)]%
        {journal_classification}
\bibfield{author}{\bibinfo{person}{Miroslaw Ochodek}, \bibinfo{person}{Miroslaw
  Staron}, \bibinfo{person}{Wilhelm Meding}, {and} \bibinfo{person}{Ola
  S{\"o}der}.} \bibinfo{year}{2022}\natexlab{}.
\newblock \showarticletitle{Automated Code Review Comment Classification to
  Improve Modern Code Reviews}. In \bibinfo{booktitle}{\emph{Software Quality:
  The Next Big Thing in Software Engineering and Quality}},
  \bibfield{editor}{\bibinfo{person}{Daniel Mendez}, \bibinfo{person}{Manuel
  Wimmer}, \bibinfo{person}{Dietmar Winkler}, \bibinfo{person}{Stefan Biffl},
  {and} \bibinfo{person}{Johannes Bergsmann}} (Eds.).
  \bibinfo{publisher}{Springer International Publishing},
  \bibinfo{address}{Cham}, \bibinfo{pages}{23--40}.
\newblock
\showISBNx{978-3-031-04115-0}


\bibitem[OpenAI(2025a)]%
        {openai_gpt5_mini}
\bibfield{author}{\bibinfo{person}{OpenAI}.} \bibinfo{year}{2025}\natexlab{a}.
\newblock \bibinfo{title}{GPT-5 mini Model | OpenAI API}.
\newblock
  \bibinfo{howpublished}{\url{https://platform.openai.com/docs/models/gpt-5-mini}}.
\newblock
\newblock
\shownote{Accessed: 2026-01-13}.


\bibitem[OpenAI(2025b)]%
        {openai_gpt5_mini_API}
\bibfield{author}{\bibinfo{person}{OpenAI}.} \bibinfo{year}{2025}\natexlab{b}.
\newblock \bibinfo{title}{OpenAI API}.
\newblock
  \bibinfo{howpublished}{\url{https://platform.openai.com/docs/guides/latest-model}}.
\newblock
\newblock
\shownote{Accessed: 2026-01-24}.


\bibitem[Pascarella et~al\mbox{.}(2018)]%
        {information_needs_in_cr}
\bibfield{author}{\bibinfo{person}{Luca Pascarella}, \bibinfo{person}{Davide
  Spadini}, \bibinfo{person}{Fabio Palomba}, \bibinfo{person}{Magiel Bruntink},
  {and} \bibinfo{person}{Alberto Bacchelli}.} \bibinfo{year}{2018}\natexlab{}.
\newblock \showarticletitle{Information Needs in Contemporary Code Review}.
\newblock \bibinfo{journal}{\emph{Proc. ACM Hum.-Comput. Interact.}}
  \bibinfo{volume}{2}, \bibinfo{number}{CSCW}, Article \bibinfo{articleno}{135}
  (\bibinfo{date}{Nov.} \bibinfo{year}{2018}), \bibinfo{numpages}{27}~pages.
\newblock
\urldef\tempurl%
\url{https://doi.org/10.1145/3274404}
\showDOI{\tempurl}


\bibitem[Rahman et~al\mbox{.}(2017)]%
        {predicting_usefulness_of_code_review_comments_rahman}
\bibfield{author}{\bibinfo{person}{Mohammad~Masudur Rahman},
  \bibinfo{person}{Chanchal~K. Roy}, {and} \bibinfo{person}{Raula~G. Kula}.}
  \bibinfo{year}{2017}\natexlab{}.
\newblock \showarticletitle{Predicting Usefulness of Code Review Comments Using
  Textual Features and Developer Experience}. In \bibinfo{booktitle}{\emph{2017
  IEEE/ACM 14th International Conference on Mining Software Repositories
  (MSR)}}. \bibinfo{pages}{215--226}.
\newblock
\urldef\tempurl%
\url{https://doi.org/10.1109/MSR.2017.17}
\showDOI{\tempurl}


\bibitem[Rahman(2024)]%
        {rahman2024}
\bibfield{author}{\bibinfo{person}{Shadikur Rahman}.}
  \bibinfo{year}{2024}\natexlab{}.
\newblock \emph{\bibinfo{title}{Enhancing Code Review for Improved Code Quality
  with Language Model-Driven Approaches}}.
\newblock MSc thesis. \bibinfo{school}{York University},
  \bibinfo{address}{Toronto, Canada}.
\newblock
\urldef\tempurl%
\url{https://hdl.handle.net/10315/41946}
\showURL{%
\tempurl}
\newblock
\shownote{Advisor: Enamul Hoque}.


\bibitem[Rigby and Bird(2013)]%
        {rigby_bird_convergent_software_peer_review_intro}
\bibfield{author}{\bibinfo{person}{Peter~C. Rigby} {and}
  \bibinfo{person}{Christian Bird}.} \bibinfo{year}{2013}\natexlab{}.
\newblock \showarticletitle{Convergent contemporary software peer review
  practices}. In \bibinfo{booktitle}{\emph{Proceedings of the 2013 9th Joint
  Meeting on Foundations of Software Engineering}} (Saint Petersburg, Russia)
  \emph{(\bibinfo{series}{ESEC/FSE 2013})}. \bibinfo{publisher}{Association for
  Computing Machinery}, \bibinfo{address}{New York, NY, USA},
  \bibinfo{pages}{202--212}.
\newblock
\showISBNx{9781450322379}
\urldef\tempurl%
\url{https://doi.org/10.1145/2491411.2491444}
\showDOI{\tempurl}


\bibitem[Sadowski et~al\mbox{.}(2018)]%
        {google_code_review_case_study}
\bibfield{author}{\bibinfo{person}{Caitlin Sadowski}, \bibinfo{person}{Emma
  S{\"o}derberg}, \bibinfo{person}{Luke Church}, \bibinfo{person}{Michal
  Sipko}, {and} \bibinfo{person}{Alberto Bacchelli}.}
  \bibinfo{year}{2018}\natexlab{}.
\newblock \showarticletitle{Modern code review: a case study at google}. In
  \bibinfo{booktitle}{\emph{Proceedings of the 40th International Conference on
  Software Engineering: Software Engineering in Practice}} (Gothenburg, Sweden)
  \emph{(\bibinfo{series}{ICSE-SEIP '18})}. \bibinfo{publisher}{Association for
  Computing Machinery}, \bibinfo{address}{New York, NY, USA},
  \bibinfo{pages}{181--190}.
\newblock
\showISBNx{9781450356596}
\urldef\tempurl%
\url{https://doi.org/10.1145/3183519.3183525}
\showDOI{\tempurl}


\bibitem[Sarker et~al\mbox{.}(2023)]%
        {toxic_review}
\bibfield{author}{\bibinfo{person}{Jaydeb Sarker}, \bibinfo{person}{Asif~Kamal
  Turzo}, \bibinfo{person}{Ming Dong}, {and} \bibinfo{person}{Amiangshu Bosu}.}
  \bibinfo{year}{2023}\natexlab{}.
\newblock \showarticletitle{Automated Identification of Toxic Code Reviews
  Using ToxiCR}.
\newblock \bibinfo{journal}{\emph{ACM Trans. Softw. Eng. Methodol.}}
  \bibinfo{volume}{32}, \bibinfo{number}{5}, Article \bibinfo{articleno}{118}
  (\bibinfo{date}{July} \bibinfo{year}{2023}), \bibinfo{numpages}{32}~pages.
\newblock
\showISSN{1049-331X}
\urldef\tempurl%
\url{https://doi.org/10.1145/3583562}
\showDOI{\tempurl}


\bibitem[Sghaier et~al\mbox{.}(2025)]%
        {curated_code_reviews}
\bibfield{author}{\bibinfo{person}{Oussama~Ben Sghaier},
  \bibinfo{person}{Martin Weyssow}, {and} \bibinfo{person}{Houari Sahraoui}.}
  \bibinfo{year}{2025}\natexlab{}.
\newblock \showarticletitle{Harnessing Large Language Models for Curated Code
  Reviews}. In \bibinfo{booktitle}{\emph{2025 IEEE/ACM 22nd International
  Conference on Mining Software Repositories (MSR)}}.
  \bibinfo{pages}{187--198}.
\newblock
\showISSN{2574-3864}
\urldef\tempurl%
\url{https://doi.org/10.1109/MSR66628.2025.00039}
\showDOI{\tempurl}


\bibitem[Shi et~al\mbox{.}(2023)]%
        {shi2023large}
\bibfield{author}{\bibinfo{person}{Freda Shi}, \bibinfo{person}{Xinyun Chen},
  \bibinfo{person}{Kanishka Misra}, \bibinfo{person}{Nathan Scales},
  \bibinfo{person}{David Dohan}, \bibinfo{person}{Ed~H Chi},
  \bibinfo{person}{Nathanael Sch{\"a}rli}, {and} \bibinfo{person}{Denny Zhou}.}
  \bibinfo{year}{2023}\natexlab{}.
\newblock \showarticletitle{Large language models can be easily distracted by
  irrelevant context}. In \bibinfo{booktitle}{\emph{International Conference on
  Machine Learning}}. PMLR, \bibinfo{pages}{31210--31227}.
\newblock


\bibitem[Slaughter({[n.\,d.]})]%
        {slaughter_conventional_comments}
\bibfield{author}{\bibinfo{person}{Paul Slaughter}.}
  \bibinfo{year}{[n.\,d.]}\natexlab{}.
\newblock \bibinfo{title}{{Conventional Comments}}.
\newblock
\newblock
\urldef\tempurl%
\url{https://conventionalcomments.org/}
\showURL{%
\tempurl}
\newblock
\shownote{Accessed 27 November 2026}.


\bibitem[Tufano et~al\mbox{.}(2024)]%
        {tufano_code_review_automation}
\bibfield{author}{\bibinfo{person}{Rosalia Tufano}, \bibinfo{person}{Ozren
  Dabi\'{c}}, \bibinfo{person}{Antonio Mastropaolo}, \bibinfo{person}{Matteo
  Ciniselli}, {and} \bibinfo{person}{Gabriele Bavota}.}
  \bibinfo{year}{2024}\natexlab{}.
\newblock \showarticletitle{Code Review Automation: Strengths and Weaknesses of
  the State of the Art}.
\newblock \bibinfo{journal}{\emph{IEEE Trans. Softw. Eng.}}
  \bibinfo{volume}{50}, \bibinfo{number}{2} (\bibinfo{date}{Feb.}
  \bibinfo{year}{2024}), \bibinfo{pages}{338--353}.
\newblock
\showISSN{0098-5589}
\urldef\tempurl%
\url{https://doi.org/10.1109/TSE.2023.3348172}
\showDOI{\tempurl}


\bibitem[Tufano et~al\mbox{.}(2022)]%
        {acr_tufano}
\bibfield{author}{\bibinfo{person}{Rosalia Tufano}, \bibinfo{person}{Simone
  Masiero}, \bibinfo{person}{Antonio Mastropaolo}, \bibinfo{person}{Luca
  Pascarella}, \bibinfo{person}{Denys Poshyvanyk}, {and}
  \bibinfo{person}{Gabriele Bavota}.} \bibinfo{year}{2022}\natexlab{}.
\newblock \showarticletitle{Using pre-trained models to boost code review
  automation}. In \bibinfo{booktitle}{\emph{Proceedings of the 44th
  International Conference on Software Engineering}} (Pittsburgh, Pennsylvania)
  \emph{(\bibinfo{series}{ICSE '22})}. \bibinfo{publisher}{Association for
  Computing Machinery}, \bibinfo{address}{New York, NY, USA},
  \bibinfo{pages}{2291--2302}.
\newblock
\showISBNx{9781450392211}
\urldef\tempurl%
\url{https://doi.org/10.1145/3510003.3510621}
\showDOI{\tempurl}


\bibitem[Tufano et~al\mbox{.}(2021)]%
        {tufano_dataset}
\bibfield{author}{\bibinfo{person}{Rosalia Tufano}, \bibinfo{person}{Luca
  Pascarella}, \bibinfo{person}{Michele Tufano}, \bibinfo{person}{Denys
  Poshyvanyk}, {and} \bibinfo{person}{Gabriele Bavota}.}
  \bibinfo{year}{2021}\natexlab{}.
\newblock \showarticletitle{Towards Automating Code Review Activities}. In
  \bibinfo{booktitle}{\emph{Proceedings of the 43rd International Conference on
  Software Engineering}} (Madrid, Spain) \emph{(\bibinfo{series}{ICSE '21})}.
  \bibinfo{publisher}{IEEE Press}, \bibinfo{pages}{163--174}.
\newblock
\showISBNx{9781450390859}
\urldef\tempurl%
\url{https://doi.org/10.1109/ICSE43902.2021.00027}
\showDOI{\tempurl}


\bibitem[Turzo and Bosu(2023)]%
        {what_makes_a_code_review_useful}
\bibfield{author}{\bibinfo{person}{Asif~Kamal Turzo} {and}
  \bibinfo{person}{Amiangshu Bosu}.} \bibinfo{year}{2023}\natexlab{}.
\newblock \showarticletitle{What makes a code review useful to OpenDev
  developers? An empirical investigation}.
\newblock \bibinfo{journal}{\emph{Empirical Software Engineering}}
  \bibinfo{volume}{29}, \bibinfo{number}{1} (\bibinfo{year}{2023}),
  \bibinfo{pages}{6}.
\newblock
\showISSN{1573-7616}
\urldef\tempurl%
\url{https://doi.org/10.1007/s10664-023-10411-x}
\showDOI{\tempurl}


\bibitem[Turzo et~al\mbox{.}(2023)]%
        {turzo_dataset}
\bibfield{author}{\bibinfo{person}{Asif~Kamal Turzo}, \bibinfo{person}{Fahim
  Faysal}, \bibinfo{person}{Ovi Poddar}, \bibinfo{person}{Jaydeb Sarker},
  \bibinfo{person}{Anindya Iqbal}, {and} \bibinfo{person}{Amiangshu Bosu}.}
  \bibinfo{year}{2023}\natexlab{}.
\newblock \showarticletitle{Towards Automated Classification of Code Review
  Feedback to Support Analytics}. In \bibinfo{booktitle}{\emph{2023 ACM/IEEE
  International Symposium on Empirical Software Engineering and Measurement
  (ESEM)}}. \bibinfo{pages}{1--12}.
\newblock
\urldef\tempurl%
\url{https://doi.org/10.1109/ESEM56168.2023.10304851}
\showDOI{\tempurl}


\bibitem[Yang et~al\mbox{.}(2023)]%
        {EvaCRC}
\bibfield{author}{\bibinfo{person}{Lanxin Yang}, \bibinfo{person}{Jinwei Xu},
  \bibinfo{person}{Yifan Zhang}, \bibinfo{person}{He Zhang}, {and}
  \bibinfo{person}{Alberto Bacchelli}.} \bibinfo{year}{2023}\natexlab{}.
\newblock \showarticletitle{EvaCRC: Evaluating Code Review Comments}. In
  \bibinfo{booktitle}{\emph{Proceedings of the 31st ACM Joint European Software
  Engineering Conference and Symposium on the Foundations of Software
  Engineering}} (San Francisco, CA, USA) \emph{(\bibinfo{series}{ESEC/FSE
  2023})}. \bibinfo{publisher}{Association for Computing Machinery},
  \bibinfo{address}{New York, NY, USA}, \bibinfo{pages}{275--287}.
\newblock
\showISBNx{9798400703270}
\urldef\tempurl%
\url{https://doi.org/10.1145/3611643.3616245}
\showDOI{\tempurl}


\bibitem[Zan et~al\mbox{.}(2023)]%
        {zan-etal-2023-large-language-models}
\bibfield{author}{\bibinfo{person}{Daoguang Zan}, \bibinfo{person}{Bei Chen},
  \bibinfo{person}{Fengji Zhang}, \bibinfo{person}{Dianjie Lu},
  \bibinfo{person}{Bingchao Wu}, \bibinfo{person}{Bei Guan},
  \bibinfo{person}{Wang Yongji}, {and} \bibinfo{person}{Jian-Guang Lou}.}
  \bibinfo{year}{2023}\natexlab{}.
\newblock \showarticletitle{Large Language Models Meet {NL}2{C}ode: A Survey}.
  In \bibinfo{booktitle}{\emph{Proceedings of the 61st Annual Meeting of the
  Association for Computational Linguistics (Volume 1: Long Papers)}},
  \bibfield{editor}{\bibinfo{person}{Anna Rogers}, \bibinfo{person}{Jordan
  Boyd-Graber}, {and} \bibinfo{person}{Naoaki Okazaki}} (Eds.).
  \bibinfo{publisher}{Association for Computational Linguistics},
  \bibinfo{address}{Toronto, Canada}, \bibinfo{pages}{7443--7464}.
\newblock
\urldef\tempurl%
\url{https://doi.org/10.18653/v1/2023.acl-long.411}
\showDOI{\tempurl}


\end{thebibliography}
